\documentclass[article,twocolumn,floats,nofootinbib,nobibnotes,superscriptaddress,10pt]{revtex4-1}

\usepackage{graphicx,amsmath,amssymb,hyperref}
\hypersetup{colorlinks=true, linkcolor=red, citecolor=magenta, urlcolor=blue}
\usepackage[colorinlistoftodos]{todonotes}
\usepackage{dcolumn}
\usepackage{xcolor,colortbl}
\usepackage{enumitem}
\usepackage{eqnarray}
\usepackage{makecell}
\usepackage{cancel}
\usepackage{etoolbox}
\usepackage{comment}
\usepackage{amsfonts,mathtools}
\usepackage{tabularx,booktabs}
\usepackage{multirow}
\usepackage{rotating}
\usepackage{xcolor}

\renewcommand{\arraystretch}{1.5}

\definecolor{josefix}{RGB}{230,110,0}

\begin{document}

\title{Primordial Non-Gaussianity with the 21-cm Power Spectrum: Forecasts for HERA}

\newcommand\affKFG{  
\affiliation{Department of Physics, Ben-Gurion University of the Negev, Be'er Sheva 84105, Israel}
}

\newcommand{\JLB}[1]{\textcolor{blue}{#1}}

\newcommand\affSL{  
\affiliation{Department of Physics, Ben-Gurion University of the Negev, Be'er Sheva 84105, Israel}
\affiliation{Department of Applied Mathematics and Theoretical Physics,
University of Cambridge, Wilberforce Road, Cambridge, CB3 0WA, UK}
}

\newcommand\affEK{
\affiliation{Department of Physics, Ben-Gurion University of the Negev, Be'er Sheva 84105, Israel}
}

\newcommand\affJF{\affiliation{Scuola Normale Superiore di Pisa, Piazza dei Cavalieri 7, 56126 Pisa, Italy}}

\newcommand\affJLB{\affiliation{Instituto de F\'isica de Cantabria (IFCA), CSIC-Univ. de Cantabria, Avda. de los Castros s/n, E-39005 Santander, Spain}}

\newcommand\affXC{
\affiliation{State Key Laboratory of Radio Astronomy and Technology, National Astronomical Observatories, Chinese Academy of Sciences, 20A Datun Road, Chaoyang District, Beijing 100101, China}
\affiliation{School of Astronomy and Space Science, University of Chinese Academy of Sciences, No.1 Yanqihu East Rd, Huairou District, Beijing 101408, China}
}

\author{Karin Finish Gutman}
\email{karinfin@post.bgu.ac.il}
\affKFG

\author{Sarah Libanore}
\affSL

\author{José L. Bernal}
\affJLB

\author{Jordan Flitter}
\affJF

\author{Xuelei Chen}
\affXC

\author{Ely D. Kovetz}
\affEK

\begin{abstract}
The statistics of primordial density fluctuations encode information about the physics of inflation. While single-field slow-roll models predict nearly Gaussian initial conditions, a broad class of alternatives generates primordial non-Gaussianity (PNG). One observable that can constrain PNG is the redshifted 21-cm signal from cosmic dawn and the epoch of reionization. This signal probes star formation across the galaxy population, including galaxies hosted by rare halos whose abundance is highly sensitive to the tail of the density distribution, hence to PNG. We implement local-type PNG, parametrized by an amplitude $f_{\rm NL}$, in both the initial conditions and the halo statistics of the 21-cm simulation code \texttt{21cmFirstCLASS}, using the Edgeworth correction for the unconditional halo mass function and the full path-integral solution for the conditional one. Within semi-numerical, excursion-set-based simulations, the direct effect of PNG on the initial density field is small, while the resulting corrections to the halo collapsed fraction shift the timing and amplitude of the 21-cm global signal, imprint a redshift-dependent signature on its power spectrum $\Delta^2_{21}(k,z)$, and alter the ionized-bubble size distribution. A Fisher forecast for full-HERA sensitivity, marginalized over ten astrophysical and cosmological parameters with HERA Phase~I and Planck 2018 priors, predicts a $1\sigma$ uncertainty of $\sigma(f_{\rm NL}) = 10.2$ for a Gaussian fiducial under moderate foreground removal, tightening to $2.2$ under optimistic foreground removal. For models in which local PNG affects only scales $k>k_{\rm cut}$, HERA improves on current UV-luminosity-function constraints and remains sensitive beyond $k_{\rm cut}\sim 1\,{\rm Mpc}^{-1}$. The 21-cm signal before the end of reionization therefore provides an independent probe of local PNG at an otherwise inaccessible cosmic epoch.
\end{abstract}

\maketitle

\section{Introduction}
\label{sec:intro}
\vspace{-.2cm}

Inflation is the standard paradigm for the early Universe: it resolves the flatness, horizon and monopole problems~\cite{1981PhRvD..23..347G, 1982PhLB..108..389L, 1982PhRvL..48.1220A} and, by stretching quantum fluctuations of the inflaton to cosmological scales, provides the seeds of all cosmic structure~\cite{1981ZhPmR..33..549M, 1983PhRvD..28..679B}. The statistics of these primordial perturbations therefore encode the physics of the inflationary epoch. Single-field slow-roll models predict fluctuations that are very nearly Gaussian, adiabatic and scale-invariant~\cite{2003JHEP...05..013M}; 
any detected departure would point to additional fields, non-canonical kinetic terms or non-trivial vacuum states~\cite{2010AdAst2010E..72C}.

The lowest-order signature of such a departure is the three-point function, or bispectrum~\cite{2004PhR...402..103B, 2020A&A...641A...9P}. The most widely studied shape is local-type primordial non-Gaussianity (PNG), in which the rescaled primordial curvature perturbation $\Phi\equiv({3}/{5})\zeta$ receives a contribution from a quadratic function of a Gaussian field~$\phi_G$,\footnote{We use the ``CMB convention'' of, e.g., Ref.~\cite{2020A&A...641A...9P}, where $\Phi\equiv(3/5)\zeta$ and hence differs from the Bardeen potential, which equals $(3/5)\zeta$ only on super-horizon scales in matter domination and is smaller on scales that enter the horizon in radiation domination.}
\begin{equation}
\Phi(\mathbf{x}) = \phi_G(\mathbf{x})
+ f_{\rm NL}\left[\phi_G^2(\mathbf{x})
- \langle \phi_G^2(\mathbf{x}) \rangle\right],
\label{eq:local_png}
\end{equation}
with $f_{\rm NL}$ setting the amplitude of the effect~\cite{2001PhRvD..63f3002K, 1990PhRvD..42.3936S}.

This form arises naturally in curvaton and multi-field scenarios~\cite{2003PhRvD..67b3503L, 2004PhR...402..103B}  and yields a bispectrum peaked in the squeezed configuration, which couples long-wavelength modes of the potential to the amplitude of small-scale fluctuations. As a result, the abundance of collapsed objects responds to their large-scale environment more strongly than in the Gaussian case, a mode coupling that underlies both the scale-dependent halo bias~\cite{2008PhRvD..77l3514D} and the collapsed-fraction signatures exploited here. Since canonical single-field inflation predicts $f_{\rm NL} \ll 1$~\cite{2003JHEP...05..013M, 2004JCAP...10..006C}, a robust detection of $|f_{\rm NL}| \gtrsim 1$ would decisively rule out the simplest models.

\begin{figure}[t]
    \centering
    \includegraphics[width=\columnwidth]{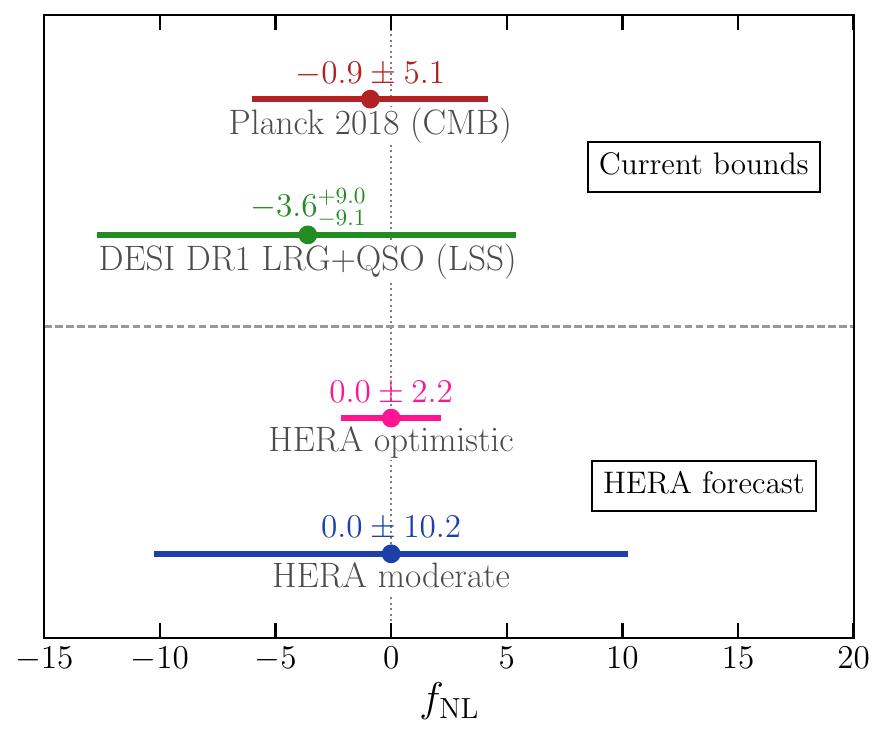}
    \caption{Comparison of $1\sigma$ ($68\%$ C.L.) constraints on local-type $f_{\rm NL}$. \textit{Top:} current bounds from the CMB bispectrum measured by Planck~\cite{2020A&A...641A...9P} and from the scale-dependent bias of DESI DR1 luminous red galaxies and quasars~\cite{2025JCAP...06..029C}. \textit{Bottom:} our baseline Fisher forecasts for HERA around fiducial $f_{\rm NL} = 0$, for scale-independent PNG. We show optimistic and moderate foreground cleaning scenarios; both include {\it Planck 2018} and HERA Phase~I priors~\cite{2022ApJ...924...51A, 2020A&A...641A...6P} on cosmological and astrophysical parameters, respectively (Table~\ref{tab:constraints}); no prior is imposed on~$f_{\rm NL}$.}
    \label{fig:atlas}
\end{figure}

The tightest bound on local PNG comes from Planck, $f_{\rm NL}=-0.9\pm5.1$ ($68\%$)~\cite{2020A&A...641A...9P}, with rapidly improving constraints from the scale-dependent bias $\Delta b\propto f_{\rm NL}/k^2$ of galaxies and quasars~\cite{2008PhRvD..77l3514D, 2008ApJ...677L..77M}: the eBOSS DR16 quasars give $f_{\rm NL}=-12\pm21$~\cite{Mueller:2021tqa} and $-4<f_{\rm NL}<27$ ($-23<f_{\rm NL}<21$ for a lower quasar response)~\cite{Cagliari:2023mkq}, and DESI DR1 finds $f_{\rm NL}=-3.6^{+9.0}_{-9.1}$~\cite{2025JCAP...06..029C} (Fig.~\ref{fig:atlas}), all at $1\sigma$ and in the CMB convention adopted here. The large-scale-structure values assume a model for the response $b_\phi$ of the tracer to the primordial potential, to which they are sensitive~\cite{2022JCAP...11..013B}.
Cross correlations with CMB lensing are more robust to imaging
systematics but currently less constraining, $\sigma(f_{\rm NL}) \approx 30$--$45$~\cite{2024JCAP...03..021K, 2025A&A...698A.177B,2026JCAP...05..098C}. Both probes are sensitive only to $f_{\rm NL}$ that affects large scales, $k\lesssim0.1\,{\rm Mpc}^{-1}$. Line-intensity mapping could extend searches based on the scale-dependent bias to higher redshift, with potential to improve the associated sensitivity, see e.g.,~Refs.~\cite{MoradinezhadDizgah:2018lac,
Karagiannis:2019jjx,Bernal:2019jdo,Gong:2020lim,Liu:2020izx, vanzan2026}.

There exist, however, scenarios in which primordial fluctuations are Gaussian on large scales and acquire non-Gaussian signatures only below a cut-off scale $k_{\rm cut}$, as realised, e.g.,~in self-interacting curvaton models in which $f_{\rm NL}(k)$ runs by orders of magnitude and may cross zero~\cite{Byrnes:2010xd}, or in single-field models with changing sound speed~\cite{2008JCAP...04..014L}. 
Such models are far more weakly constrained. On scales $k\sim1$-$10\,{\rm Mpc}^{-1}$ they can be probed only through tracers of the halo abundance, which depends on the density field smoothed over $R=(3M_h/4\pi\bar\rho_m)^{1/3}$, and is thus sensitive to non-Gaussianity at $k\sim R^{-1}$. Ref.~\cite{2021JCAP...01..010S} took this route and used the UV luminosity function (UVLF) of Hubble galaxies at $z=4$-$8$, hosted by $M_h \gtrsim 10^{10}\,M_\odot$ halos, to constrain $f_{\rm NL} = 71^{+426}_{-237}$ ($2\sigma$) for models having $k_{\rm cut} = 0.1\,{\rm Mpc}^{-1}$. Although this possibility has not yet been explicitly explored, line-intensity mapping is expected to improve constraints on these models through its indirect sensitivity to small-scale structure, particularly when the voxel intensity distribution is combined with the power spectrum~\cite{Libanore:2022ntl,Sabla:2024dxz}.

\begin{figure*}
    \centering
    \includegraphics[width=\textwidth]{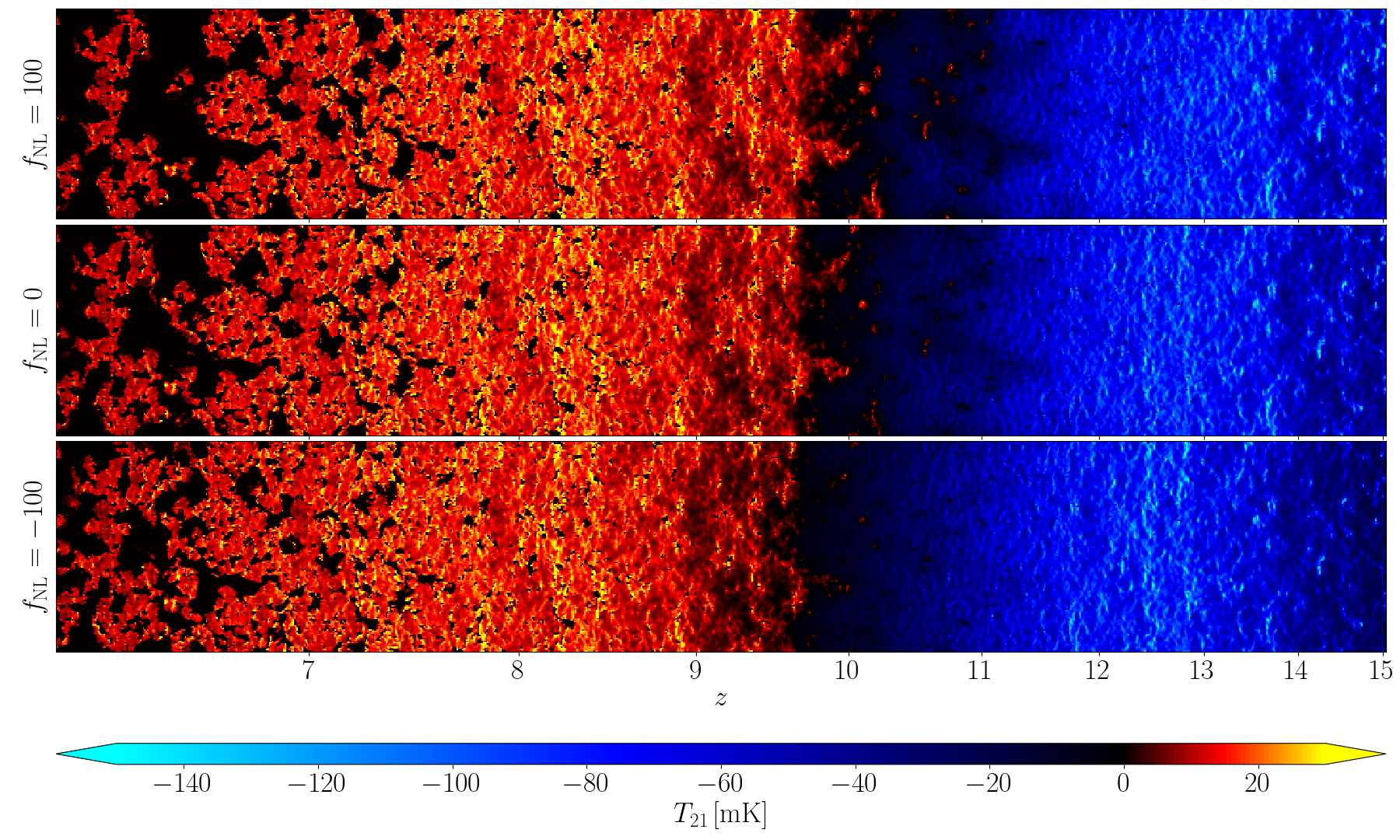}\vspace*{-.2cm}
    \caption{Lightcone slices of the simulated 21-cm brightness temperature $T_{21}$ from $z \simeq 6$ to $15$ for $f_{\rm NL} = +100$, $0$ and $-100$ (top to bottom), generated with \texttt{21cmFirstCLASS} including the PNG corrections described in Sec.~\ref{sec:method}; the vertical axis spans the $300\,{\rm Mpc}$ transverse size of the box. The transition from absorption (blue) to emission (red), driven by X-ray heating, occurs earlier for positive and later for negative $f_{\rm NL}$; at lower $z$, the ionized regions (black) are larger and more connected for $f_{\rm NL} > 0$.\vspace*{-.2cm} }
    \label{fig:slices}
\end{figure*}

The redshifted 21-cm line sourced by neutral hydrogen offers a complementary handle that reaches even smaller scales and higher redshifts~\cite{2006PhR...433..181F, 2012RPPh...75h6901P, 2004PhRvL..92u1301L, 2006PhRvL..97z1301C}. In the optically thin limit, its brightness temperature against the cosmic microwave background (CMB) is
\begin{equation}
\begin{split}
T_{21} \simeq 27\, x_{\rm HI}\,(1 + \delta_b)\,
&\frac{H(z)}{H(z) + \partial_r v_r} \\
&\times \left(1 - \frac{T_{\rm CMB}}{T_S}\right)
\left(\frac{1+z}{10}\right)^{1/2} \, {\rm mK},
\end{split}
\label{eq:t21_thin}
\end{equation}
where $x_{\rm HI}$ is the neutral fraction, $\delta_b$ the baryon overdensity,
$T_S$ the spin temperature~\cite{1952AJ.....57R..31W, 1958PIRE...46..240F},
and $\partial_r v_r$ the line-of-sight peculiar-velocity gradient, which modifies the 21-cm optical depth of the expanding gas~\cite{2012MNRAS.422..926M}. \footnote{This term arises from radiative transfer through the expanding gas and acts in real space, unlike the redshift-space displacement of the signal along the line of sight~\cite{2012MNRAS.422..926M}; our simulations include both, the latter through the sub-cell scheme of Ref.~\cite{2018MNRAS.477.3217G}.}
 Because $T_{21}$ depends jointly on the ionization state, density and thermal history of the gas, it tracks the intergalactic medium (IGM) from the early absorption phase, when Lyman-$\alpha$ photons from the first galaxies couple $T_S$ to the cold gas, through emission, once X-rays heat the IGM, to its disappearance, during the Epoch of Reionization (EoR)~\cite{Chen:2003gc,2007MNRAS.376.1680P}. Each transition is sourced by star formation in atomic-cooling halos, $M_h \sim 10^{9}$-$10^{10}\,M_\odot$ at $z \sim 10$-$20$; contribution may also arise from smaller mass, molecular-cooling halos. These are smaller than halos probed by the UVLF: their abundance is set by the density field smoothed on scales $k \sim$ a few ${\rm Mpc}^{-1}$, and is therefore sensitive to PNG. Consequently, the evolution of the 21-cm signal and its fluctuations, quantified by the dimensionless power spectrum $\Delta^2_{21}(k,z)$, can be used to constrain $f_{\rm NL}$.
Figure~\ref{fig:slices} illustrates how PNG shifts the timing of the evolution of the brightness temperature and the morphology of ionized regions.

The idea of using the high-redshift IGM to probe PNG is not new~\cite{Chen:2003sw,2009MNRAS.394..133C, 2011PhRvL.107m1304J, 2013PhRvD..88b3534L}, but has so far focused exclusively on the reionization field. In particular, Ref.~\cite{2013PhRvD..88b3534L} applied an analytical bubble model to a non-Gaussian density field and found that the imprint of $f_{\rm NL}$ on the ionization history is largely degenerate with the ionizing efficiency, whereas the ionized field acquires a distinctive $\propto1/k^2$ scale-dependent bias. They projected constraints competitive with the CMB only for a cosmic-variance-limited survey, since foreground removal eliminates the low-$k$ modes on which this signature is strongest. A similar bias contribution $\propto k^{-2}$ from PNG was explored in Ref.~\cite{Kokron:2025yma} to build a `zero linear bias' statistic from 21-cm intensity maps; however, nonlinear contributions to the 21-cm bias due to gravitational collapse hinder the sensitivity to $f_{\rm NL}$ only through this effect.

These analyses can be extended in two important respects. First, they were restricted to the EoR, discarding the cosmic-dawn signal, where the relevant halos are rarer and the relevance of the non-Gaussian correction to their abundance grows; an effect on the global 21-cm signal was noted in the appendix of Ref.~\cite{2021JCAP...01..010S}. Second, the halo statistics relied on a large-scale-environment approximation of the non-Gaussian conditional collapsed fraction. A more detailed formulation  was obtained in Ref.~\cite{2013MNRAS.428.2765D} using the path-integral extension of the excursion-set formalism~\cite{2010ApJ...711..907M, 2010ApJ...717..526M}. 
Their conditional collapsed fraction provides the analytic foundation of this work.

Here, we compute the imprint of local PNG on the full 21-cm signal, from cosmic dawn through the EoR, and forecast the sensitivity of upcoming 21-cm interferometers to $f_{\rm NL}$. We implement local PNG consistently in \texttt{21cmFirstCLASS}~\cite{2024PhRvD.109d3512F, 2024PhRvD.109d3513F, Flitter:2024eay}, extension of the semi-numerical simulation \texttt{21cmFASTv3}~\cite{2011MNRAS.411..955M} interfaced with the Boltzmann-solver \texttt{CLASS}~\cite{Lesgourgues:2011re}. We include PNG in the initial conditions, through Eq.~\eqref{eq:local_png}, and in the halo mass function (HMF): the unconditional HMF via the same Edgeworth correction used for the UVLFs~\cite{2000ApJ...541...10M, 2008JCAP...04..014L, 2021JCAP...01..010S}, and the conditional HMF that drives the excursion-set ionization algorithm via the complete expression of Ref.~\cite{2013MNRAS.428.2765D}. 
We compute the 21-cm power spectrum on the lightcones simulated with our modified version of \texttt{21cmFirstCLASS}, and perform a Fisher forecast for the expected sensitivity of the Hydrogen Epoch of Reionization Array (HERA)~\cite{2017PASP..129d5001D}.
When Planck 2018 and HERA Phase~I priors are included, we find $\sigma_{f_{\rm NL}} = 10.2$ assuming moderate foreground cleaning, improving to $\sigma_{f_{\rm NL}} = 2.2$ in the optimistic case ($28.3$ and $3.5$ without priors, respectively). In a second step, we restrict PNG to affect modes above the cut-off scale $k_{\rm cut}$ and repeat the forecast. Our 21-cm results are competitive with UVLF forecasts in Ref.~\cite{2021JCAP...01..010S} for comparable scales, and remain sensitive to models with higher~$k_{\rm cut}$.

The rest of the paper is organized as follows. In Sec.~\ref{sec:method} we describe how local PNG affects the initial conditions, unconditional and conditional halo mass function. Section~\ref{sec:21cm} summarizes how we model the 21-cm signal in \texttt{21cmFirstCLASS} and shows the impact of local PNG on its global signal, power spectrum and on the ionized-bubble size distribution. Section~\ref{sec:forecasts} introduces our forecast analysis, and Sec.~\ref{sec:results} presents the results. We conclude in Sec.~\ref{sec:conclusions}. Further detail and discussion is provided in the Appendices: App.~\ref{app:cond_derivation} details the non-Gaussian halo statistics and App.~\ref{app:saddlepoint} tests the validity of the perturbative corrections. Finally, in App.~\ref{app:png_21cmFASTv4} we quantify the impact of non-Gaussian initial conditions on the latest version of \texttt{21cmFAST} (\texttt{v4},~Ref.~\cite{Davies:2025wsa}), further demonstrating the need for the correction to the halo mass function when using the excursion-set formalism. Our code is publicly available on GitHub.\footnote{\url{https://github.com/slibanore/21cmFirstCLASS_NG}}

\section{Method}
\label{sec:method}
\vspace{-.3cm}
Implementing local non-Gaussianity in an excursion-set-based simulation requires modifying both the initial density field and the collapsed-fraction statistics that convert it into halos hosting star-forming galaxies.
We first review the Gaussian excursion-set baseline of \texttt{21cmFirstCLASS} (Sec.~\ref{subsec:excursion_set}). We then introduce how local PNG affects the primordial bispectrum and the density field, and how we numerically compute it (Sec.~\ref{subsec:png_moments}), and explain why injecting PNG into the initial conditions alone does not change the signal significantly (Sec.~\ref{subsec:ng_ic}).
Finally, we present the corrections we implement into the conditional and unconditional collapsed fraction and HMF (Sec.~\ref{subsec:ng_fcoll}). The interested reader can find in Appendix~\ref{app:cond_derivation} a more detailed derivation of the non-Gaussian halo statistics, in Appendix~\ref{app:saddlepoint} a discussion on the validity of the perturbative corrections, and in Appendix~\ref{app:png_21cmFASTv4} a comparison with \texttt{21cmFASTv4} results when non-Gaussian initial conditions are introduced. 
\vspace{-.4cm}

\subsection{Collapsed fraction and halo mass function \\ in the excursion-set formalism}
\label{subsec:excursion_set}
\vspace{-.3cm}

In the excursion-set (extended Press--Schechter) formalism~\cite{1974ApJ...187..425P, 1991ApJ...379..440B, 1993MNRAS.262..627L}, the linear density field around a given point, smoothed on progressively smaller scales, performs a random walk in the variance $S\equiv\sigma^2(M_h)$. Throughout, we use $S$ rather than $\sigma^2$, with a subscript indicating the mass scale on which it is evaluated. 
A mass element is assigned to a halo of mass $M_h$ when its trajectory first crosses the collapse barrier $\delta_c$ at $S$. Throughout, variances and higher moments are evaluated at $z=0$, and the redshift dependence is carried by the barrier, $\delta_c(z)=1.686/D(z)$, with $D(z)$ the linear growth factor normalized to unity today. 

For Gaussian initial conditions and a top-hat filter in Fourier space, successive steps of the walk are uncorrelated (the walk is Markovian), and the first-crossing problem can be solved analytically.
In fact, the fraction of trajectories that have crossed the barrier by $S_{min}=\sigma^2(M_{\rm min})$ is the fraction of mass in halos $M_h\geq M_{\rm min}$, i.e.,~the collapsed fraction,
\begin{equation}
    f^{\rm gm}_{\rm coll}(M_{\rm min},z) \equiv \int_{M_{\rm min}}^{\infty}
    \frac{M_h}{\bar\rho_m}\,\frac{dn}{dM_h}\,dM_h
    = \mathrm{erfc}\!\left(\frac{\delta_c(z)}{\sqrt{2S_s}}\right),
    \label{eq:fcoll_def}
\end{equation}
where $dn/dM_h$ is the HMF and $\bar\rho_m$ the mean matter density; the superscript ``{gm}" denotes that this quantity is Gaussian and Markovian. 
The derivative of Eq.~\eqref{eq:fcoll_def}, $\partial f_{\rm coll}/\partial S_s$, is the {first-crossing rate}, i.e.,~the probability per unit variance that a trajectory crosses the barrier for the first time at $S_s$, from which the HMF follows as
\begin{equation}
    \frac{dn}{dM_h} = \frac{\bar\rho_m}{M_h}\frac{\partial f_{\rm coll}}{\partial S_s}\left|\frac{dS_s}{dM_h}\right|.
    \label{eq:hmf}
\end{equation}
Given the explicit link between HMF and collapsed fraction, throughout the paper we use them interchangeably.

A similar construction applies to trajectories constrained to pass through a given point $(S_l,\delta_l)$, which describes a region of Lagrangian mass $M_l$\footnote{Throughout, the subscripts $l$ and $s$ refer to long and short wavelength modes, i.e., to the large environmental scale and the smaller halo scale, respectively, so that $S_l\equiv S(M_l)<S_s\equiv S(M_s)$.} with mean linear overdensity $\delta_l$ (extrapolated to $z=0$). In this case, the fraction of mass collapsed into halos having $M_h=M_s<M_l$ is the conditional collapsed fraction,
\begin{equation}
    f^{\rm gm}_{\rm coll}(S_s\,|\,\delta_l,S_l)(z) =
    \mathrm{erfc}\!\left(\frac{\delta_c(z)-\delta_l}{\sqrt{2\,(S_s-S_l)}}\right).
    \label{eq:fcoll_cond_gauss}
\end{equation}
Equation~\eqref{eq:fcoll_cond_gauss} is Eq.~\eqref{eq:fcoll_def} with the origin of the walk shifted from $(0,0)$ to $(S_l,\delta_l)$, and its derivative $\partial f^{\rm gm}_{\rm coll}/\partial S_s$ is the conditional first-crossing rate, which yields the conditional HMF. Equations~\eqref{eq:fcoll_def} and~\eqref{eq:fcoll_cond_gauss} make explicit the link between the halo abundance
and the amplitude of the underlying smoothed density field.
\vspace{-.4cm}

\subsubsection{Numerical implementation}
\vspace{-.2cm}

The unconditional and conditional collapsed fractions and HMFs enter \texttt{21cmFASTv3} and \texttt{21cmFirstCLASS} at two distinct levels. The unconditional quantities set the globally averaged star-formation rate and the associated emissivities. The conditional ones are evaluated with $\delta_l$ taken to be the linear\footnote{See Ref.~\cite{Flitter:2024eay} for discussion of the use of linear or non-linear density evolution in the context of 21-cm simulations. } overdensity smoothed on a scale $R_l$ and centred on the cell of interest, and serve two purposes: at the cell scale they give the inhomogeneous star-formation rate that sources the Lyman-$\alpha$ and X-ray fields, while across a range of filter scales they drive the excursion-set ionization criterion, which tests, from large to small $R_l$, whether a region has produced enough ionizing photons to ionize itself~\cite{2004ApJ...613....1F, 2011MNRAS.411..955M}. The conditional quantities (computed with the Press--Schechter HMF) are normalized so that their volume average reproduces the corresponding unconditional ones (computed with the Sheth--Tormen HMF~\cite{2011MNRAS.411..955M, 2004ApJ...609..474B}); this approach has been shown to work well on simulations~\cite{Schneider:2020xmf}.

We apply our non-Gaussian corrections consistently at both levels.
Two properties of this baseline determine the impact of $f_{\rm NL}$. (i) The only statistics of the density field queried by Eqs.~\eqref{eq:fcoll_def}--\eqref{eq:fcoll_cond_gauss} are the variances $S_{\{h,s,l\}}$ and the local linear overdensity $\delta_l$. 
(ii) Non-zero PNG both skews the one-point distribution of the smoothed density and correlates the steps of the random walk across smoothing scales, rendering it non-Markovian~\cite{2010ApJ...711..907M, 2010ApJ...717..526M}, so that the formulas above no longer apply. Property (i) implies that non-Gaussian initial conditions can affect the excursion-set formulas only through a negligible shift of $\delta_l$, since $S_{\{h,s,l\}}$ are unchanged at first order in $f_{\rm NL}$ (Sec.~\ref{subsec:ng_ic}); property (ii) identifies the corrected first-crossing rates as the channel through which the effect must be inserted (Sec.~\ref{subsec:ng_fcoll}).
\vspace{-.4cm}

\subsection{Local PNG and the three-point moments of the smoothed density field}
\label{subsec:png_moments}
\vspace{-.2cm}

The primordial bispectrum sourced by the local map of Eq.~\eqref{eq:local_png} is
\begin{equation}
    B_\Phi(k_1,k_2,k_3) = 2 f_{\rm NL}\left[ P_\Phi(k_1)P_\Phi(k_2) + \mathrm{2~perms.} \right],
    \label{eq:bispectrum}
\end{equation}
which peaks in the squeezed configuration~\cite{2001PhRvD..63f3002K}.
At leading order in $f_{\rm NL}$, Eq.~\eqref{eq:bispectrum} is the \emph{only} new statistic of the field: the correction to the power spectrum, and hence to $S(M)$, arises at $\mathcal{O}(f_{\rm NL}^2)$ and is consistently neglected throughout this work.

The effect of $f_{\rm NL}$ on halo abundance enters through the connected three-point moments of the smoothed density field. Since computing the conditional HMF involves two smoothing scales, i.e.,~the halo scale $R_s$ and the environmental scale $R_l > R_s$, non-Gaussian corrections depend on the four combinations
\begin{equation}
\begin{aligned}
    \mu_{sss} &\equiv \langle\delta_s^3\rangle_c ,
    & \qquad \mu_{ssl} &\equiv \langle\delta_s^2\delta_l\rangle_c ,\\
    \mu_{lll} &\equiv \langle\delta_l^3\rangle_c ,
    & \qquad \mu_{sll} &\equiv \langle\delta_s\delta_l^2\rangle_c ,
\end{aligned}
\label{eq:four_moments}
\end{equation}
where the subscript $c$ stands for connected; the unconditional HMF only requires $\mu_{sss}$. 
The three-point moments are computed from the primordial bispectrum as
\begin{equation}
\begin{split}
    \langle \delta_i \delta_i \delta_j \rangle_c
    = \int \frac{d^3k}{(2\pi)^3} \int \frac{d^3k_1}{(2\pi)^3}\,
    &\Theta_{\rm cut}\,\mathcal{M}_j(k)\,\mathcal{M}_i(k_1)\\
    &\times\mathcal{M}_i(q)\, B_\Phi(k,k_1,q),
\end{split}
    \label{eq:tpf_integral}
\end{equation}
with $\mathbf{q}=-(\mathbf{k}+\mathbf{k}_1)$ to close the triangle, and
\begin{equation}
    \Theta_{\rm cut}\equiv\Theta(k-k_{\rm cut})\,\Theta(k_1-k_{\rm cut})\,\Theta(|\mathbf{q}|-k_{\rm cut}),
    \label{eq:theta_cut}
\end{equation}
which sets the bispectrum to zero whenever any of its three wavenumbers lies below $k_{\rm cut}$. The kernel
\begin{equation}
    \mathcal{M}_i(k) = \frac{5}{3}\, T(k)\, W(k, M_i)
    \label{eq:kernel}
\end{equation}
relates $\Phi$ to the density smoothed on the scale of mass $M_i$~\cite{2008JCAP...04..014L, 2021JCAP...01..010S}. Here $T(k) \equiv \delta_m(k, z=0)/\zeta(k)$ is the linear matter density transfer
function at $z=0$, computed with \texttt{CLASS}; with this definition $T(k) \propto k^2$
on large scales, so no explicit Poisson factor appears. The factor $5/3$ follows from
the definition $\Phi \equiv (3/5)\,\zeta$. Finally, $W(k, M_i)$ is the Fourier transform of a
real-space top-hat filter of Lagrangian radius
$R_i = \left(3M_i/4\pi\bar{\rho}_m\right)^{1/3}$~\cite{2021JCAP...01..010S}.
Following the hybrid approach adopted in much of the non-Gaussian HMF literature, we evaluate the variance and the moments with a real-space top-hat, which preserves the physical halo-mass assignment, while the first-crossing solutions assume a sharp-$k$ filter; the associated filter-memory corrections are neglected~\cite{2010ApJ...711..907M}. 
Following Ref.~\cite{2021JCAP...01..010S}, we also consider non-Gaussianity restricted to small scales, imposed by the factor $\Theta_{\rm cut}$ in Eq.~\eqref{eq:tpf_integral}, which acts on all three sides of the triangle.
Increasing $k_{\rm cut}$ suppresses the skewness for halos much heavier than $M_{\rm cut}=4\pi\bar\rho_m k_{\rm cut}^{-3}/3$~\cite{2021JCAP...01..010S}. For $k_{\rm cut}\lesssim10^{-3}\,{\rm Mpc}^{-1}$, $M_{\rm cut}$ lies far above any halo mass relevant here, and we recover standard scale-independent local PNG. This is the setup adopted in Secs.~\ref{sec:forecasts}--\ref{subsec:results_constraints}. Larger values of $k_{\rm cut}$ correspond to the scale-dependent scenario of Ref.~\cite{2021JCAP...01..010S}, whose main UVLF bound is derived for $k_{\rm cut}=0.1\,{\rm Mpc}^{-1}$; we explore this case in Sec.~\ref{subsec:results_scale_dependent}. 
In practice, we pre-compute all the moments in Eq.~\eqref{eq:four_moments} and their derivatives with respect to $M_s$, needed in Eq.~\eqref{eq:hmf}, on a grid in $(\log M_s,\log M_l)$, at the same stage as the other \texttt{CLASS}-derived tables, and we then interpolate at run time.
\vspace{-.3cm}

\subsection{PNG initial conditions}
\label{subsec:ng_ic}
\vspace{-.2cm}

In the default Gaussian run, \texttt{21cmFirstCLASS} builds the Fourier-space density box directly as a Gaussian random field: for each mode it draws two independent numbers $a, b$ and sets $\delta(\mathbf{k}) = \sqrt{VP_m(k)/2}(a+ib)$, where $V$ is the volume of the box and $P_m(k)$ the matter power spectrum at $z=0$. The symmetry $\delta(\mathbf{-k})=\delta^*(\mathbf{k})$, with `$^*$' denoting the conjugate, is enforced to ensure that $\delta(\boldsymbol{k})$ is a real field. When non-Gaussian initial conditions are requested, we instead realize the primordial field. The Gaussian part $\phi_G(\mathbf{k})$ is drawn in the same way from
\begin{equation}
    P_\Phi(k) = \frac{9}{25}\, A_s \left(\frac{k}{0.05~{\rm Mpc}^{-1}}\right)^{n_s-1} \frac{2\pi^2}{k^3},
    \label{eq:pphi}
\end{equation}
where the factor $9/25=(3/5)^2$ fixes $\Phi=(3/5)\zeta$.
We then apply an inverse-Fourier-transform to real space, and apply Eq.~\eqref{eq:local_png}: $\phi_G(\mathbf{x})$ is squared, the mean $\langle\phi_G^2\rangle$ is measured directly from the realization, and subtracted. 
Squaring $\phi_G$ in real space generates modes up to twice the Nyquist frequency of the grid, which are aliased onto resolved modes. These can be removed with the Orszag $3/2$ de-aliasing rule~\cite{1971JAtS...28.1074O}, by zero-padding the potential in Fourier space onto a grid of linear size $3N/2$ before the product and truncating back to $N$ afterwards. In our implementation the padding factor is a free parameter; we verified that de-aliasing has no significant impact on our results, hence our simulations use a padding factor of $N=1$.

The result of this procedure is transformed back to Fourier space and added to $\phi_G(\mathbf{k})$ with weight $f_{\rm NL}$. The non-Gaussian field is then converted into the linear density field at $z=0$ through
\begin{equation}
    \delta_{\rm NG}(\mathbf{k}) = \mathcal{M}(k)\,\Phi_{\rm NG}(\mathbf{k}),
    \quad \mathcal{M}(k) = \frac{5}{3}\, T(k),
    \label{eq:poisson_map}
\end{equation}
i.e. Eq.~\eqref{eq:kernel} without smoothing;
from this moment on, the implementation returns to the standard \texttt{21cmFirstCLASS} setup and the density box is evolved as in the Gaussian case. 

As previously mentioned, this modification of the initial conditions is performed at first order in $f_{\rm NL}$, and does not affect $S(M)$. By property (i) of Sec.~\ref{subsec:excursion_set}, if we were to rely on the Gaussian excursion-set formulas that \texttt{21cmFirstCLASS} implements by default, the only effect in the simulation would be a fractional shift in the distribution of the overdensities, of order $f_{\rm NL}\phi_G \sim 3\times10^{-3}$ for $f_{\rm NL}\sim\mathcal{O}(100)$, far too small to change the barrier-crossing statistics. Indeed, Figures~\ref{fig:saddle} and~\ref{fig:PNG_21cmFASTv4} show that non-Gaussian initial conditions alone are indistinguishable from the Gaussian run, both in the global signal and in the power spectrum. In an $N$-body simulation, by contrast, halos form through gravitational dynamics, which automatically respond to the primordial bispectrum. A semi-numerical code has no such step, so the effect of $f_{\rm NL}$ must be inserted explicitly into the collapsed fraction.
\vspace{-.3cm}

\subsection{PNG corrections to the halo statistics}
\label{subsec:ng_fcoll}
\vspace{-.2cm}

\begin{figure}[t!]
    \centering
    \includegraphics[width=\linewidth]{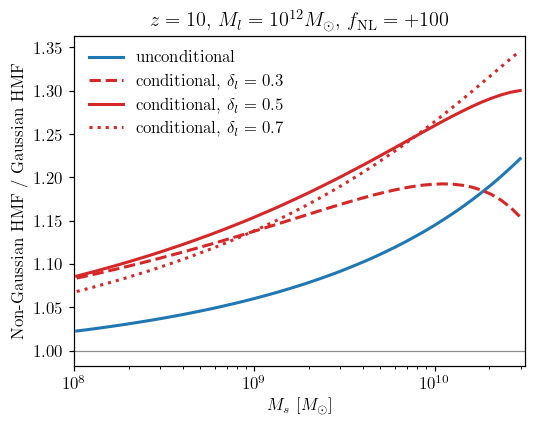}
    \caption{Non-Gaussian correction to the HMF at $z=10$ for $f_{\rm NL}=100$. The blue curve is the unconditional correction from the Edgeworth expansion of Eq.~\eqref{eq:edgeworth}; the red curves are the conditional correction from Eq.~\eqref{eq:fcoll_correction} inside a region of mass $M_l=10^{12}M_\odot$ at three linear overdensities $\delta_l$.}
    \label{fig:ratio}
\end{figure}

We now use the moments of Eq.~\eqref{eq:four_moments} to correct the unconditional HMF, which sets the globally averaged emissivities (Sec.~\ref{subsubsec:uncond}), and the conditional HMF, which sets the local star formation and ionization (Sec.~\ref{subsubsec:cond}). Figure~\ref{fig:ratio} shows the correction for both cases. A positive $f_{\rm NL}$ boosts the abundance of rare halos, with an enhancement that grows with the peak height $\nu_c$. The conditional correction departs from the unconditional one by an amount that depends on the local overdensity, which is why the two must be treated separately rather than through a single global rescaling. 
\vspace{-.4cm}

\subsubsection{Unconditional halo mass function}
\label{subsubsec:uncond}
\vspace{-.2cm}

The unconditional HMF follows from the probability that $\delta_{M_h}$, i.e.,~the density smoothed on the scale of mass $M_h$, exceeds $\delta_c$. For weak non-Gaussianity, the probability density function (PDF) of $\delta_{M_h}$ can be expanded around the Gaussian in an Edgeworth series~\cite{2000ApJ...541...10M, 2008JCAP...04..014L},
\begin{equation}
\begin{split}
    p(\delta_{M_h}) \approx p_{\rm G}(\delta_{M_h})\bigg[ 1 &+ \frac{\kappa_3}{6} H_3(\nu) + \frac{\kappa_3^2}{72} H_6(\nu) \\
    &+ \frac{\kappa_3^3}{1296} H_9(\nu) + \cdots \bigg],
\end{split}
    \label{eq:edgeworth}
\end{equation}
where $\nu = \delta/\sigma(M_h)$, with $\sigma(M_h)\equiv\sqrt{S(M_h)}$ the root mean square of the smoothed density, $\kappa_3 = \mu_{sss}(M_h)/\sigma^3(M_h)$ is the reduced skewness, and $H_n$ are the Hermite polynomials; we retain terms up to third order in $\kappa_3$ following Ref.~\cite{2021JCAP...01..010S}. Integrating Eq.~\eqref{eq:edgeworth} above the barrier gives the collapsed fraction, and its derivative with respect to mass gives the HMF (App.~\ref{app:uncond};~\cite{2021JCAP...01..010S}). The result is a multiplicative correction to the Gaussian HMF,
\begin{equation}
\begin{split}
    &\left.\frac{dn}{dM}\right|_{\rm NG} = \left.\frac{dn}{dM}\right|_{\rm G} \times R_{\rm EW}, \\
    &R_{\rm EW} = 1 + \sum_{n=1}^{3} c_n\,\kappa_3^{\,n-1}
    \left[ \kappa_3\, H_{3n}(\nu_c) - n\,\frac{\kappa_3'}{\nu_c'}\, H_{3n-1}(\nu_c) \right],
\end{split}
    \label{eq:R_EW}
\end{equation}
where $c_n=1/(6^n\,n!)$, the prime denotes $d/dM_h$, and $\nu_c=\sqrt{a_{\rm ST}}\,\delta_c/\sigma(M_h)$, with $a_{\rm ST}$ the Sheth--Tormen parameter~\cite{1999MNRAS.308..119S}. Both terms in the bracket arise from differentiating the collapsed fraction with respect to mass: the first because the barrier height $\nu_c$ depends on $M_h$ through $\sigma(M_h)$, and the second because the skewness $\kappa_3$ itself depends on $M_h$. 

\vspace{-.4cm}

\subsubsection{Conditional halo mass function}
\label{subsubsec:cond}
\vspace{-.2cm}

The conditional first-crossing rate of Sec.~\ref{subsec:excursion_set} is where the non-Markovian character of the walk is essential. Refs.~\cite{2010ApJ...711..907M, 2010ApJ...717..526M} showed that the excursion-set first-crossing problem can be formulated as a path integral over trajectories $\{\delta(S)\}$ absorbed at the barrier. Discretizing the walk, $W(\delta_0;\ldots;\delta_n;S_n)$ is the probability density that a trajectory passes through the values $\delta_1,\ldots,\delta_n$ at variances $S_1,\ldots,S_n$ without crossing the barrier. To first order in the connected three-point function, this weight is corrected as
\begin{equation}
    W(\delta_0;\ldots;\delta_n;S_n) \approx W^{\rm gm} - \frac{1}{6} \sum_{i,j,k=1}^{n} \langle \delta_i \delta_j \delta_k \rangle_c\, \partial_i \partial_j \partial_k\, W^{\rm gm},
    \label{eq:W_correction}
\end{equation}
where $\partial_i\equiv\partial/\partial\delta_i$, $W^{\rm gm}$ is the Gaussian--Markovian weight, and higher connected moments are neglected. The three-point correlators, $\langle\delta_i\delta_j\delta_k\rangle_c$, couple steps at different smoothing scales, so the walk is no longer Markovian. Ref.~\cite{2013MNRAS.428.2765D} used this framework to derive the conditional collapsed fraction for a general primordial bispectrum: splitting the sum in Eq.~\eqref{eq:W_correction} into steps above and below the environmental scale and Taylor-expanding the three-point function at leading order (Appendix~\ref{app:cond_derivation}), the correction organizes itself into three combinations of the moments of Eq.~\eqref{eq:four_moments},
\begin{align}
    \mathcal{A} &\equiv \mu_{sss} - \mu_{lll} + 3\,\mu_{sll} - 3\,\mu_{ssl}, \nonumber\\
    \mathcal{B} &\equiv \mu_{lll} + \mu_{ssl} - 2\,\mu_{sll}, \label{eq:ABC}\\
    \mathcal{C} &\equiv \mu_{sll} - \mu_{lll}, \nonumber
\end{align}
each multiplying a geometric factor that depends only on $(\delta_c, \delta_l, S_s, S_l)$:
\begin{equation}
\begin{split}
    f_{\rm coll} &= f^{\rm gm}_{\rm coll} + f^{(1)}_{\rm coll}, \\
    f^{(1)}_{\rm coll} &= \left[ \frac{\mathcal{A}}{3}\left( \frac{\delta_c-\delta_l}{S_s-S_l} - \frac{1}{\delta_c-\delta_l} \right) + \mathcal{B}\,\psi + \mathcal{C}\,\omega \right] \frac{\partial f^{\rm gm}_{\rm coll}}{\partial S_s},
\end{split}
    \label{eq:fcoll_correction}
\end{equation}
where $f^{\rm gm}_{\rm coll}$ is in Eq.~\eqref{eq:fcoll_cond_gauss}, and
\begin{equation}
\begin{split}
    \psi &= \frac{\delta_c - \Delta\,\mathcal{K}}{S_l}, \\
    \omega &= \frac{S_s-S_l}{S_l^2\,\Delta}
    \left[ \delta_l^2 - S_l - 2\,\delta_c\Delta\,(\mathcal{K}-1) \right],
\end{split}
    \label{eq:psi_omega}
\end{equation}
with $\Delta \equiv \delta_c - \delta_l$ and $\mathcal{K} \equiv \coth\!\left(\delta_c\Delta/S_l\right)$.

Since $\mathcal{A}=\langle(\delta_s-\delta_l)^3\rangle_c$, the $\mathcal{A}$ term is the skewness of the density increment between the environmental and halo scales, i.e.,~the conditional analogue of the unconditional correction, while the $\mathcal{B}$ and $\mathcal{C}$ terms couple the halo scale to its environment through the mixed moments. The conditional HMF follows by differentiating Eq.~\eqref{eq:fcoll_correction} with respect to $M_s$ at fixed environment, which acts on both the geometric factors and the mass dependence of $\mu_{sss}$, $\mu_{ssl}$ and $\mu_{sll}$ (Appendix~\ref{app:cond_derivation}).

A central methodological choice concerns the approximations applied to Eq.~\eqref{eq:fcoll_correction}. Previous applications to reionization~\cite{2013PhRvD..88b3534L} used its large-barrier limit, $\delta_c^2\gg S_l$ and $\delta_c\gg|\delta_l|$, and neglected the $\mathcal{C}$ term. In the ionization algorithm, however, the relevant regions are those close to the ionization threshold, where $\delta_l$ is comparable to $\delta_c$, and the bubble and halo scales are not widely separated. We therefore retain the full expression of Ref.~\cite{2013MNRAS.428.2765D}, with all four moments and the exact geometric factors; the large-barrier limit is kept only for comparison (App.~\ref{app:large_barrier}). 

Both the conditional and unconditional corrections are truncated expansions in the primordial cumulants and for large $|f_{\rm NL}|$ or large overdensities this truncation breaks down. We studied the range of validity of the expansion (see App.~\ref{app:saddlepoint} for details); all the results presented in the following are obtained in a range over which our implementation is reliable.
\vspace{-.4cm}

\section{The 21-cm signal}
\label{sec:21cm}
\vspace{-.2cm}
This section summarizes how a modification of the collapsed fraction and HMF propagates into the 21-cm observables; for a complete treatment see, e.g.,~the reviews in Refs.~\cite{2006PhR...433..181F, 2012RPPh...75h6901P}.

The observables are the brightness temperature of the 21-cm line relative to the radio background, Eq.~\eqref{eq:t21_thin}, and its spatial fluctuations, which we characterize through the dimensionless power spectrum
\begin{equation}
\begin{aligned}
&\Delta^2_{21}(k,z) = \frac{k^3}{2\pi^2}P_{21}(k,z),
\\
&\big\langle \delta T_{21}(\mathbf{k},z)\delta T^*_{21}(\mathbf{k}',z)\big\rangle = (2\pi)^3 P_{21}(k,z)\delta^{(3)}_D(\mathbf{k}-\mathbf{k}'),
\end{aligned}
\end{equation}
where $\delta T_{21} = T_{21} - \bar{T}_{21}$ represents the fluctuation with respect to the mean, $\delta_D$ is the Dirac delta, and the brackets denote the ensemble average.
The evolution of the signal is governed by the spin temperature, set by the competition between three couplings,
\begin{equation}
T_S^{-1} = \frac{x_\gamma T_\gamma^{-1} + x_{\rm coll} T_K^{-1} + x_\alpha T_c^{-1}}{x_\gamma + x_{\rm coll} + x_\alpha},
\label{eq:TS}
\end{equation}
with $T_K$ the gas kinetic temperature, $T_c \simeq T_K$ the colour temperature of the Lyman-$\alpha$ radiation field, $x_\gamma$ the coupling to the CMB, $x_{\rm coll}$ the collisional coupling, and $x_\alpha$ the Wouthuysen–Field coupling coefficient, proportional to the local Lyman-$\alpha$ flux $J_\alpha$.
Equations~\eqref{eq:t21_thin} and~\eqref{eq:TS} show that, once the cosmology is fixed, the signal is determined by three fields: 
$J_\alpha$, which couples $T_S$ to $T_K$; the X-ray heating rate, which raises $T_K$ above the adiabatic cooling track; and the neutral fraction $x_{\rm HI}$. All three are related to the same quantity, the star-formation rate density. We model the star-formation rate density in a region of Lagrangian mass $M_l$ and linear matter overdensity $\delta_l$, centred on position $\mathbf{x}$, as
\begin{equation}
\begin{split}
    \dot{\rho}_*(\mathbf{x}, z) = &\,\frac{\bar{\rho}_b \left[1 + \delta_b^{\rm NL}(\mathbf{x}, z)\right]}{t_* H^{-1}(z)}\\
    &\times\int dM_h\, f_*(M_h)\, \frac{M_h}{\bar{\rho}_m}\,\frac{dn}{dM_h}\bigg|_{\delta_l, M_l},
\end{split}
    \label{eq:sfrd}
\end{equation} 
where $\bar{\rho}_b$ and $\bar{\rho}_m$ are the mean comoving baryon and matter densities, $f_*(M_h)$ is the star-formation efficiency, $t_*$ parametrizes the star-formation timescale in units of the Hubble time $H^{-1}(z)$, and ${\rm d}n/{\rm d}M_h|_{\delta_l, M_l}$ is the conditional HMF, obtained from the conditional collapsed fraction through Eq.~\eqref{eq:hmf}. The conditional HMF is evaluated with the linear matter overdensity $\delta_l$, consistently with the excursion-set formalism, and counts halos per unit Lagrangian volume. The prefactor $1+\delta_b^{\rm NL}$, where $\delta_b^{\rm NL}$ is the non-linear baryon overdensity smoothed on the same scale and evolved with second-order Lagrangian perturbation theory~\cite{Flitter:2024eay}, converts this into a density per unit comoving (Eulerian) volume, and therefore traces the gas actually present in the region. The ionization field is built on the same mass integral through the excursion-set criterion, which computes when the ionizing photons produced within it exceed the hydrogen atoms it contains
\begin{equation}
\bar{n}_{\rm ion}(\mathbf{x}, z | \delta_l, M_l) \geq (1 + \bar{n}_{\rm rec})(1 - \bar{x}_e),
\label{eq:ionization}
\end{equation}
with $\bar{n}_{\rm ion}$ the number of ionizing photons that escaped into the IGM per baryon, $\bar{n}_{\rm rec}$ the cumulative number of recombinations per baryon, and $\bar{x}_e$ the ionized fraction already present in the region from partial ionizations. Here, $\bar{n}_{\rm ion}$ is given by an integral of the same form as Eq.~\eqref{eq:sfrd}, weighted additionally by the escape fraction $f_{\rm esc}(M_h)$ and the ionizing-photon yield per baryon.

Primordial non-Gaussianity enters this chain only through the HMF: the conditional HMF in Eqs.~\eqref{eq:sfrd} and~\eqref{eq:ionization} is multiplied by $R_{\rm cond}(M_h,z\,|\,\delta_l,M_l)$ of Eq.~\eqref{eq:app_Rcond}, and everything downstream is unchanged.
Because $R_{\rm cond}$ sits inside the mass integral, its effect is not a simple rescaling of $\dot{\rho}_*$: the correction grows with the peak height $\nu \propto \delta_c/\sigma(M_h)$ and therefore reweights the integrand towards the rarest halos. Because $R_{\rm cond}$ also depends on the large-scale overdensity $\delta_l$, the conditional correction changes the spatial distribution of ionizing and heating sources. The reweighting shifts the timing of cosmic dawn, while the spatial modulation alters the statistics at fixed global history and prevents the signature from being entirely reabsorbed into the astrophysical parameters. On large scales, the coupling between halo and environment makes the collapsed fraction respond to the long-wavelength potential. As shown in Ref.~\cite{2013PhRvD..88b3534L}, this gives the ionization field a $\propto k^{-2}$ scale-dependent bias, analogous to the one measured in galaxy clustering. In our implementation the same coupling also modulates the SFR that sources the Lyman-$\alpha$ and X-ray backgrounds.

\subsection{Imprint of $f_{\rm NL}$ on the 21-cm signal}
\label{subsec:results_signal}

\begin{figure}[t]
    \centering
    \includegraphics[width=\columnwidth]{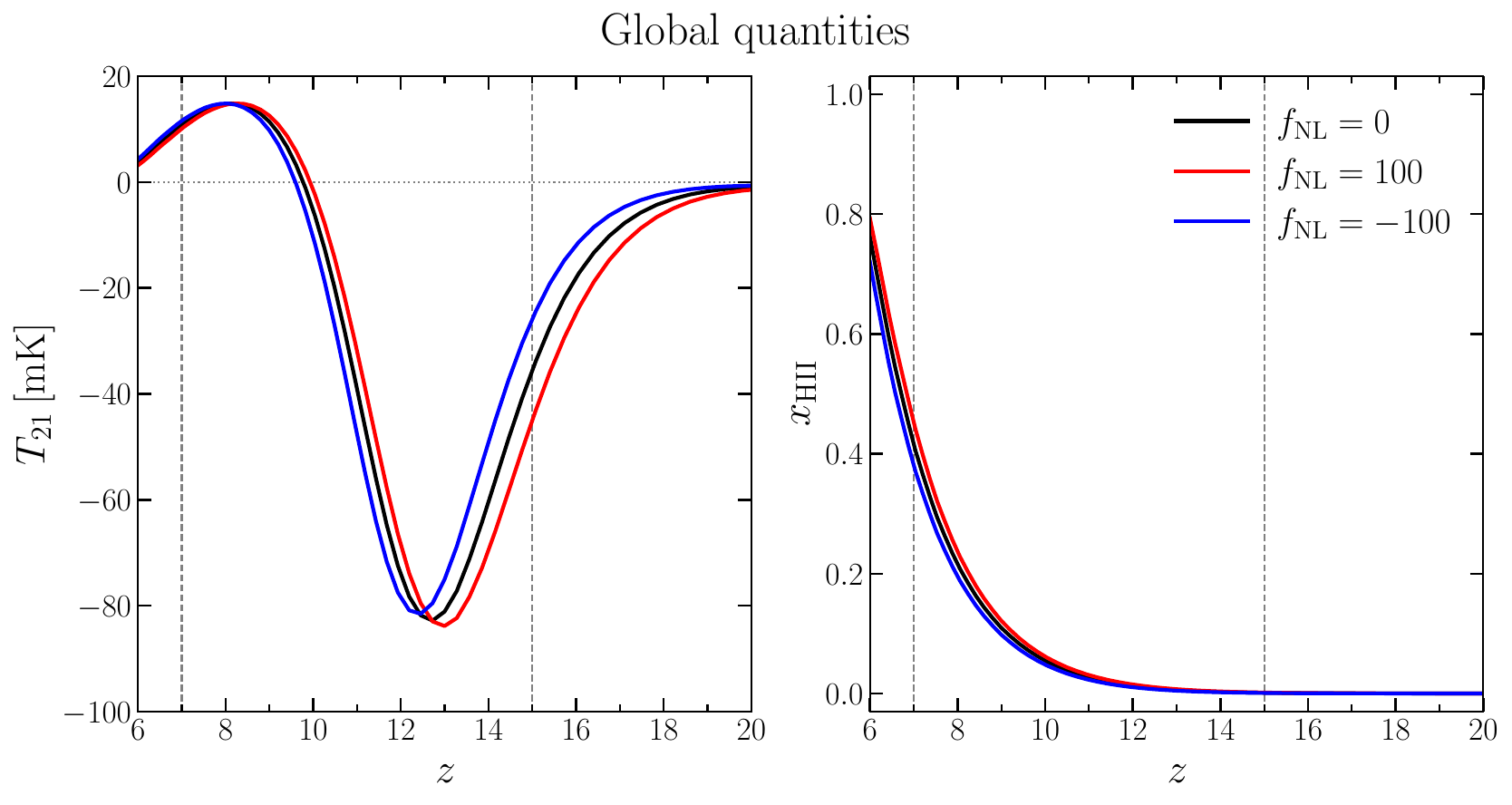}
    \caption{Effect of local PNG on the global 21-cm observables, for
    $f_{\rm NL} = 0$ (black), $+100$ (red) and $-100$ (blue), with all other parameters fixed to the fiducial values of Table~\ref{tab:constraints}. Throughout, $|f_{\rm NL}| = 100$ is adopted \emph{purely for visualization}: it is excluded by the bounds of Fig.~\ref{fig:atlas}. \textit{Left:} the global signal $T_{21}(z)$. \textit{Right:} the mean ionized fraction $x_{\rm HII}(z)$. Dashed vertical lines mark the redshifts at which the power spectra in the bottom row of Fig.~\ref{fig:ps} are shown.}
    \label{fig:global}
\end{figure}

\begin{figure}[t]
    \centering
    \includegraphics[width=\columnwidth]{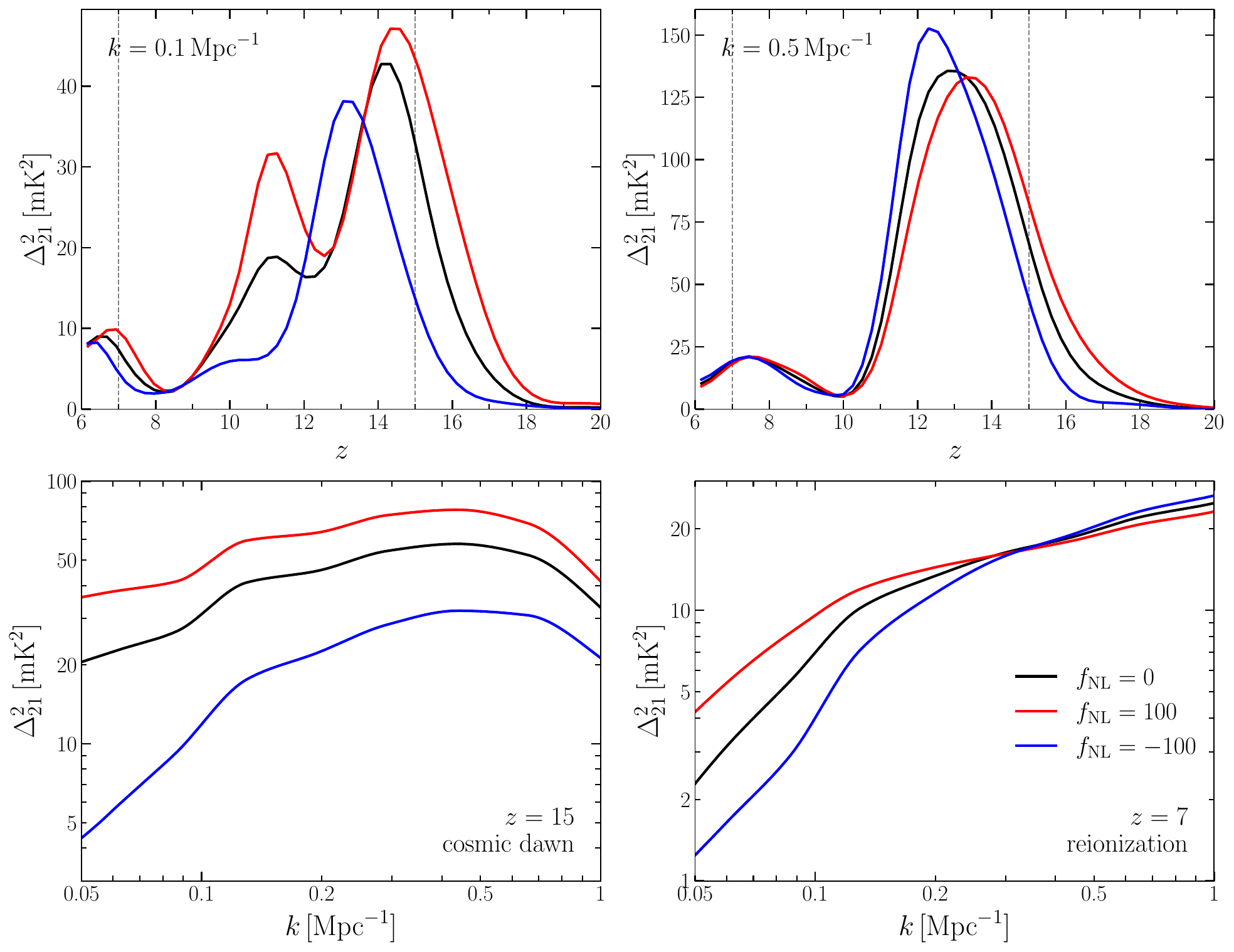}
    \caption{21-cm power spectrum for the same simulations as in Fig.~\ref{fig:global}, with $f_{\rm NL} = 0$ (black), $+100$ (red) and $-100$ (blue). \textit{Top:} $\Delta^2_{21}$ as a function of redshift at $k = 0.1\,{\rm Mpc}^{-1}$ (left) and $k = 0.5\,{\rm Mpc}^{-1}$ (right); dashed vertical lines mark the redshifts shown in the bottom row. \textit{Bottom:} $\Delta^2_{21}$ as a function of $k$ at $z \simeq 15$, during cosmic dawn (left), and at $z \simeq 7$, during reionization (right).}
    \label{fig:ps}
\end{figure}

\vspace{-.2cm}
Figure~\ref{fig:global} shows the 21-cm global signal $T_{21}(z)$ and the mean ionized fraction $x_{\rm HII}(z)$,\footnote{$x_{\rm HII}$ is the volume fraction of fully ionized regions identified by the criterion of Eq.~\eqref{eq:ionization}. It differs from $\bar{x}_e$, the free-electron fraction of the largely neutral IGM outside these regions, set by the residual ionization after recombination and by X-rays.} while Fig.~\ref{fig:ps} shows the power spectrum $\Delta^2_{21}(k,z)$. All the plots show $f_{\rm NL} = 0$ and $\pm 100$ with all astrophysical and cosmological parameters fixed to their fiducial values. The large value $|f_{\rm NL}| = 100$, already excluded by CMB observations, is chosen purely to make the effects visible by eye; the Fisher forecast of Sec.~\ref{sec:fisher} relies on the linear response around $f_{\rm NL}=0$ established there.

The imprint follows from the modified halo abundance: positive $f_{\rm NL}$ skews the distribution of smoothed density fluctuations toward high values, increasing the number of rare, star-forming halos at early times and advancing the onset of Lyman-$\alpha$ coupling and X-ray heating; negative $f_{\rm NL}$ delays them. Since the conditional collapsed fraction is rescaled to the global mean, the shift of the mean signal is set by the unconditional correction $R_{\rm EW}$ of Eq.~\eqref{eq:R_EW}, while the conditional correction redistributes the collapsed fraction spatially. Accordingly, the absorption minimum of $T_{21}(z)$ shifts toward higher redshift and slightly deepens for $f_{\rm NL} = +100$, and shifts toward lower redshift for $f_{\rm NL} = -100$, while the reionization history is only mildly perturbed: the shift in $x_{\rm HII}(z)$ remains small over the whole range shown. The imprint is therefore strongest during the X-ray heating epoch ($z \approx 11$--$16$), before reionization is underway, and is not captured by observables of the ionization history alone.

The power spectrum responds to the same change of timing. Its two high-redshift peaks, commonly associated with the epochs of Lyman-$\alpha$ coupling and X-ray heating~\cite{2007MNRAS.376.1680P}, are displaced along $z$ in the same direction as the absorption minimum, with an amplitude response that depends on scale and on the sign of $f_{\rm NL}$. At $k = 0.1\,{\rm Mpc}^{-1}$, the peak at $z \simeq 11$ is enhanced by almost a factor of two for $f_{\rm NL} = +100$, whereas for $f_{\rm NL} = -100$ it is reduced to a weak shoulder and the signal is dominated by a single peak at $z \simeq 13$. At $k = 0.5\,{\rm Mpc}^{-1}$ the peak shifts in redshift for both signs, but its height changes only slightly for $f_{\rm NL} = +100$, while for $f_{\rm NL} = -100$ it rises by $\sim 12\%$. These asymmetric responses to $\pm f_{\rm NL}$ are consistent with the nonlinear dependence of the collapsed-fraction corrections on the skewness (Sec.~\ref{subsec:ng_fcoll}), combined with the nonlinear response of the signal to a shift in timing. At $z\simeq15$ (bottom left of Fig.~\ref{fig:ps}), the response grows towards large scales, from $\sim30\%$ at $k\simeq1\,{\rm Mpc}^{-1}$ to a factor of $\sim2$ ($\sim5$) for $f_{\rm NL}=+100$ ($-100$) at $k=0.05\,{\rm Mpc}^{-1}$, reflecting both the shift in timing and the environmental coupling discussed in Sec.~\ref{sec:21cm}.
The third peak, produced by reionization itself, responds differently. There the shift in timing is largely reabsorbed by the ionizing efficiency, but the dependence of the collapsed-fraction correction on the local overdensity changes where ionized regions form rather than only how many ionizing photons are available. At $z\simeq7$ (bottom right of Fig.~\ref{fig:ps}), the response changes sign at $k\simeq0.3\,{\rm Mpc}^{-1}$: $f_{\rm NL}>0$ moves power to large scales, as expected for larger, more connected ionized regions (Fig.~\ref{fig:slices}). This is also evident in the bubble size distribution, as Ref.~\cite{2013PhRvD..88b3534L} first suggested and as we investigate in the next section.

\vspace{-.4cm}

\subsection{Ionized-bubble morphology}
\label{subsec:results_bubbles}

\vspace{-.2cm}

\begin{figure}[t]
    \centering
    \includegraphics[width=\columnwidth]{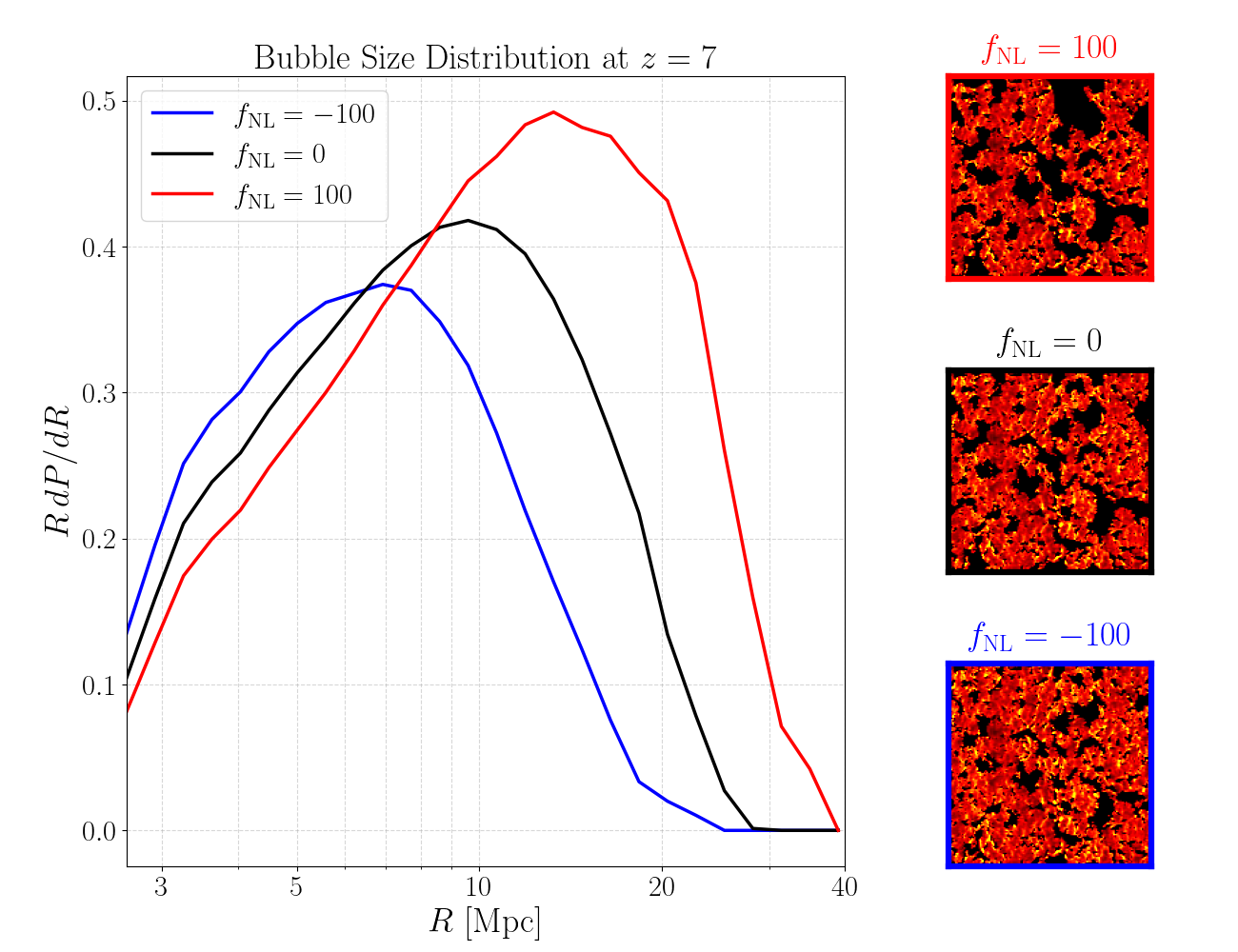}
    \caption{\textit{Left:} ionized-bubble size distributions at $z=7$ for $f_{\rm NL} = 0, \pm 100$ at fixed fiducial parameters, measured with the spherical-smoothing method of Refs.~\cite{2007ApJ...654...12Z, 2013PhRvD..88b3534L} with threshold $x_{\rm th} = 0.9$ (see text). Positive $f_{\rm NL}$ shifts the distribution toward larger bubbles. \textit{Right:} corresponding slices of the 21-cm brightness temperature boxes at the same redshift, $300\,{\rm Mpc}$ on a side, with frame colors matching the curves on the left; ionized regions appear black, and their larger (smaller) extent for positive (negative) $f_{\rm NL}$ tracks the shift of the distribution.}
    \label{fig:bsd}
\end{figure}

Figure~\ref{fig:bsd} shows the size distribution of ionized regions at $z = 7$ for the same three simulations. To obtain them, we implemented the algorithm described in Refs.~\cite{2007ApJ...654...12Z, 2013PhRvD..88b3534L}: we smooth the ionization field with spherical top-hat filters of decreasing radius $R$, from half the box size down to the cell size, and assign to each cell the largest $R$ at which the smoothed ionized fraction reaches a threshold $x_{\rm th} = 0.9$; cells that never cross the threshold are counted as neutral. The fractions of ionized cells assigned to each radius bin are normalized to unity, so that the histogram gives the probability that a randomly chosen ionized cell lies in a bubble of a given radius. We omit the two smallest radii, comparable to the cell size, where bubbles are not resolved; the normalization includes all radii, and all three distributions vanish below the largest radius shown. 

Positive $f_{\rm NL}$ shifts the distribution toward larger radii and extends its large-$R$ tail, while negative $f_{\rm NL}$ compresses it, consistent with the maps in Figs.~\ref{fig:slices} and~\ref{fig:bsd}. Since the comparison is at fixed redshift and astrophysics, the three runs have slightly different $x_{\rm HII}$, and part of the displacement reflects the shifted timing of reionization rather than a change of morphology at fixed ionized fraction, as also noted by Ref.~\cite{2013PhRvD..88b3534L}.

\vspace{-.4cm}

\section{Running forecasts}
\label{sec:forecasts}
\vspace{-.2cm}

To simulate the 21-cm signal from cosmic dawn through the epoch of
reionization, we use \texttt{21cmFirstCLASS} with the non-Gaussian implementation of
Sec.~\ref{sec:method}. Each run uses a box
of side $L = 300\,{\rm Mpc}$ with $N_{\rm cell} = 150$ cells per side,
covering wavenumbers from the fundamental mode
$k_{\rm min} = 2\pi/L \simeq 0.02\,{\rm Mpc}^{-1}$, to the Nyquist
frequency $k_{\rm Nyq} = \pi N_{\rm cell}/L \simeq 1.57\,{\rm Mpc}^{-1}$.
The non-Gaussian moments in
Eq.~\eqref{eq:tpf_integral} are computed and tabulated independently from the sizes of the box and the cells, hence extend down to the Lagrangian scales of the source halos, below the grid resolution.

Each run produces a lightcone of the brightness temperature down to
$z = 6$; we split it into 15 equal redshift bins along the line of sight,
compute $\Delta^2_{21}(k)$ in each, and interpolate in redshift to the
centers of the HERA frequency bands (Sec.~\ref{sec:detectors}). All
runs include subcell redshift-space distortions, spin-temperature fluctuations and inhomogeneous recombinations, but not Lyman-$\alpha$ or CMB heating of the IGM. Parameters not varied in the forecast
 are fixed to the code defaults, in particular the turnover mass $\log_{10}(M_{\rm turn}/M_\odot) = 8.7$ and the star-formation timescale $t_* = 0.5$.\footnote{Fixing these parameters is a standard choice in 21-cm forecasts, see e.g.~\cite{2024PhRvD.109d3512F}. Changes in these parameters can always be reabsorbed in the star formation efficiency, which captures any potential degeneracy with $f_{\rm NL}$.}
\vspace{-.4cm}

\subsection{The Fiducial Setup}
\label{sec:fiducial}
\vspace{-.2cm}

Our fiducial model is Gaussian, $f_{\rm NL} = 0$, with the cosmological
parameters set to the Planck~2018 best-fit values~\cite{2020A&A...641A...6P}
and the astrophysical parameters to values consistent with current
high-$z$ UVLF and HERA Phase~I
constraints~\cite{2019MNRAS.484..933P, 2022ApJ...924...51A}; all
fiducial values are listed in Table~\ref{tab:constraints}. Unless stated
otherwise, we take $k_{\rm cut} = 10^{-3}\,{\rm Mpc}^{-1}$ in
Eq.~\eqref{eq:tpf_integral}, which recovers scale-independent local PNG;
restricting the non-Gaussianity to small scales with larger $k_{\rm cut}$,
as in Ref.~\cite{2021JCAP...01..010S}, is considered in
Sec.~\ref{subsec:results_scale_dependent}.

The astrophysical model follows the parametrization of
Refs.~\cite{2019MNRAS.484..933P, 2022MNRAS.511.3657M}, in which the
properties of the galaxies hosted by atomic-cooling halos scale as power
laws of the halo mass. The fraction of baryons converted into stars and
the fraction of ionizing photons escaping into the IGM are
\begin{equation}
\begin{split}
    f_*(M_h) &= \min\left[1,\, f_{*,10}\left(\frac{M_h}{10^{10}\,M_\odot}\right)^{\alpha_*}\right], \\
    f_{\rm esc}(M_h) &= \min\left[1,\, f_{{\rm esc},10}\left(\frac{M_h}{10^{10}\,M_\odot}\right)^{\alpha_{\rm esc}}\right],
\end{split}
    \label{eq:astro_model}
\end{equation}

both capped at unity, with the star-formation rate
${\rm SFR}(M_h,z) = f_*(M_h)\,(\Omega_b/\Omega_m)\,M_h/(t_*\,H^{-1}(z))$, 
and a duty
cycle $\exp(-M_{\rm turn}/M_h)$ suppressing star formation below the
turnover mass. 
We include only popII stars in atomic-cooling galaxies, without
molecular-cooling minihalos, as in the \texttt{21cmFAST} analysis of
HERA Phase~I~\cite{2022ApJ...924...51A}.
\vspace{-.4cm}

\subsection{Fisher formalism}
\label{sec:fisher}
\vspace{-.2cm}

We use the Fisher matrix formalism (see, e.g., Ref.~\cite{2010LNP...800..147V} for a review) to forecast the sensitivity of HERA to $f_{\rm NL}$. 

Our parameter vector is $\boldsymbol{\theta} = \{f_{\rm NL},\, \boldsymbol{\theta}_{\rm astro},\, \boldsymbol{\theta}_{\rm cosmo}\}$, comprising the eleven parameters of Table~\ref{tab:constraints}. 
The cosmological block consists of the five $\Lambda$CDM parameters
$\{h, \Omega_b, \Omega_m, A_s, n_s\}$, where $h=H_0/100\,{\rm km/s/Mpc}$ is the reduced Hubble constant, and $A_s$ and $n_s$ are the amplitude and tilt of the primordial power spectrum of scalar perturbations following the conventions used in the \textit{Planck} analysis. 
These set the linear
matter power spectrum and hence $\sigma(M)$, so that, like $f_{\rm NL}$,
they modulate the abundance of the halos that source the first
galaxies. In addition, $\Omega_b$ and $\Omega_m$ enter the
star-formation rate and, together with $h$,
set the mean hydrogen density and expansion rate that normalize
$T_{21}$ in Eq.~\eqref{eq:t21_thin}. 

The Fisher matrix for the 21-cm power spectrum is
\begin{equation}
F_{\alpha\beta} \,=\, \sum_{z}\sum_{k}
\frac{1}{\sigma^2_{\Delta^2_{21}}(k,z)}\,
\frac{\partial \Delta^2_{21}(k,z)}{\partial \theta_\alpha}\,
\frac{\partial \Delta^2_{21}(k,z)}{\partial \theta_\beta}\,,
\label{eq:fisher}
\end{equation}
where the sums run over the valid $(k,z)$ range defined in Sec.~\ref{sec:detectors}, and $\sigma_{\Delta^2_{21}}(k,z)$ is the $1\sigma$ uncertainty on the power spectrum computed with \texttt{21cmSense}~\cite{2013AJ....145...65P, 2014ApJ...782...66P, 2024JOSS....9.6501M}, which combines thermal noise and cosmic variance assuming that all measured modes are independent and Gaussian. Equation~\eqref{eq:fisher} accordingly takes the covariance to be diagonal, neglecting correlations between $(k,z)$ bins. The simulated power spectra are linearly interpolated to these values before the derivatives are taken. 
We compute the derivatives with three-point finite differences of the
power spectra measured from the simulations for each parameter set.\footnote{We checked that they are unchanged when the step is halved or a five-point stencil is used.} All realizations share the same random seed, so as to cancel sample variance in the derivatives. Our baseline forecast adds priors on all parameters except $f_{\rm NL}$: the priors for the cosmological parameters correspond to the full covariance of the Planck~2018 base-$\Lambda$CDM TT,TE,EE+lowE+lensing analysis~\cite{2020A&A...641A...6P}, extracted from the public chains.\footnote{\url{https://irsa.ipac.caltech.edu/data/Planck/release_3/ancillary-data/}} For the astrophysical parameters we adopt a Gaussian prior using the symmetrized $1\sigma$ widths of the HERA Phase~I posteriors~\cite{2022ApJ...924...51A}, obtained with the same galaxy model but with $M_{\rm turn}$, $t_*$ and the X-ray spectral parameters also free. Since these posteriors are markedly non-Gaussian, as shown by their asymmetric intervals in Table~\ref{tab:constraints}, we neglect their correlations.

No prior is placed on $f_{\rm NL}$, so that its constraint remains independent of the CMB bispectrum. To isolate the information in the 21-cm data alone, we also report results without any external prior on any parameter.
\vspace{-.4cm}

\subsection{Detector specifications}
\label{sec:detectors}
\vspace{-.2cm}

HERA, in its designed configuration, consists of 331 closely packed antennas of $14\,$m diameter, arranged in a hexagonal core, observing in the band $50$-$250\,$MHz. Our analysis uses the range $50$-$225\,$MHz, divided into 22 frequency bands of $8\,$MHz with 82 channels each, corresponding to redshift bins spanning $z \simeq 5.3$-$27.4$; we assume 540 days of observation with 6 hours per day, for a total integration time of $t_o \simeq 3240\,{\rm hr}$.

We estimate the noise $\sigma_{\Delta^2_{21}}(k,z)$ with the public code
\texttt{21cmSense}~\cite{2013AJ....145...65P, 2014ApJ...782...66P,
2024JOSS....9.6501M}, which accounts for cosmic variance, instrumental
noise, and foreground avoidance, assuming a system temperature
$T_{\rm sys} = T_{\rm sky} + T_{\rm rcv}$ with $T_{\rm rcv} = 100\,$K and
$T_{\rm sky} = 60\,{\rm K}\,(\nu/300\,{\rm MHz})^{-2.55}$. The noise is
computed for the fiducial power spectrum. 
Foreground cleaning is modeled removing modes beyond
the wedge in cylindrical $k$-space~\cite{2014ApJ...782...66P}: in the
\emph{moderate} scenario, the contaminated region extends
$0.1\,h\,{\rm Mpc}^{-1}$ beyond the horizon limit on the line-of-sight
modes $k_\parallel$, while in the \emph{optimistic} scenario the wedge is limited by the full width at half maximum of the primary beam, retaining scales down to
$k \simeq 0.03\,{\rm Mpc}^{-1}$, compared with $0.08\,{\rm Mpc}^{-1}$
for moderate foregrounds.

In practice, the $(k,z)$ values entering our forecasts are all those for
which \texttt{21cmSense} returns a finite, positive noise, so that
wedge-contaminated and unmeasured modes are excluded automatically.
As for the redshift range, since our lightcones end at $z = 6$,
we consider 19 bands centered at
$z \simeq 6.2$-$25.3$.

We also run the forecast for the low-frequency instrument of the Square Kilometre
Array (SKA-Low)~\cite{2015aska.confE...1K, 2019arXiv191212699B}. Despite
its substantially larger collecting area, a forecast with the same
pipeline does not improve on HERA for $f_{\rm NL}$. We attribute this to
the scales involved: the sensitivity of an interferometer on the largest
scales is set by the density of short baselines rather than by
collecting area~\cite{2014ApJ...782...66P}, and HERA's close-packed
hexagon of 14-m dishes is optimized for these scales, while the larger
and more widely spaced SKA-Low stations are not. We therefore adopt
HERA as our baseline instrument, using the moderate and optimistic
foreground scenarios to bracket the achievable sensitivity.

\vspace{-.4cm}

\section{Results}
\label{sec:results}
\vspace{-.2cm}

In this section we present the constraints on $f_{\rm NL}$, first for scale-independent PNG (Sec.~\ref{subsec:results_constraints}) and then for a primordial bispectrum restricted to small scales (Sec.~\ref{subsec:results_scale_dependent}).

\vspace{-.4cm}

\subsection{Constraints on $f_{\rm NL}$}
\label{subsec:results_constraints}
\vspace{-.2cm}

With the priors of Sec.~\ref{sec:fisher}, our baseline forecast for the amplitude of HERA constraints on local PNG is
\begin{equation}
    \sigma(f_{\rm NL}) = 10.2 \;\; \text{(moderate)}\,, \quad
    \sigma(f_{\rm NL}) = 2.2 \;\; \text{(optimistic)}\,.
    \label{eq:sigma_fnl}
\end{equation}
The two differ by a factor of $\sim 5$, due to the fact that the optimistic scenario accesses more $k$ bins near the wedge and retains larger scales, where the impact of $f_{\rm NL}$ is stronger, at all redshifts.

\begin{table}[t]
\renewcommand{\arraystretch}{1.3}
\begin{ruledtabular}
\begin{tabular}{lccc}
 & & \multicolumn{2}{c}{21-cm only} \\
Parameter & Fiducial & Moderate & Optimistic \\
\colrule
$f_{\rm NL}$                  & $0$                       & $28.3$   & $3.5$     \\
$\log_{10} f_{*,10}$          & $-1.25^{+0.20}_{-0.38}$   & $0.10$   & $0.024$   \\
$\alpha_*$                    & $0.50^{+0.12}_{-0.09}$    & $0.17$   & $0.036$   \\
$\log_{10} f_{{\rm esc},10}$  & $-1.35^{+0.59}_{-0.36}$   & $0.12$   & $0.024$   \\
$\alpha_{\rm esc}$            & $0.00^{+0.32}_{-0.54}$    & $0.13$   & $0.030$   \\
$\log_{10}(L_X/{\rm SFR})$    & $40.50^{+0.88}_{-1.17}$   & $0.042$  & $0.0080$  \\
\colrule
$h$                           & $0.6736\pm0.0054$         & $0.0099$ & $0.0016$  \\
$\Omega_b$                    & $0.0493\pm0.0006$        & $0.0014$ & $0.00031$ \\
$\Omega_m$                    & $0.3153\pm0.0073$         & $0.0077$ & $0.0014$  \\
$10^9 A_s$                    & $2.100\pm0.029$           & $0.19$   & $0.034$   \\
$n_s$                         & $0.9649\pm0.0042$         & $0.027$  & $0.0046$  \\
\end{tabular}
\end{ruledtabular}
\caption{Fiducial values with their $1\sigma$  prior intervals (Sec.~\ref{sec:fisher}), and marginalized $1\sigma$ uncertainties from the 21-cm power spectrum alone (uninformative priors), for HERA under the moderate and optimistic foreground scenarios of Sec.~\ref{sec:detectors}. Astrophysical Gaussian priors are from HERA Phase~I~\cite{2022ApJ...924...51A}, while for cosmological parameters we adopt the full covariance matrix and the fiducials from Planck 2018~\cite{2020A&A...641A...6P}.}
\label{tab:constraints}
\end{table}

To isolate what the 21-cm data alone deliver, Table~\ref{tab:constraints} gives the marginalized $1\sigma$ uncertainties on all eleven parameters without external priors: $\sigma(f_{\rm NL})=28.3$ (moderate) and $3.5$ (optimistic). In the optimistic scenario, the priors improve the constraint only modestly, from $3.5$ to $2.2$.

\begin{figure}[t]
    \centering
    \includegraphics[width=\columnwidth]{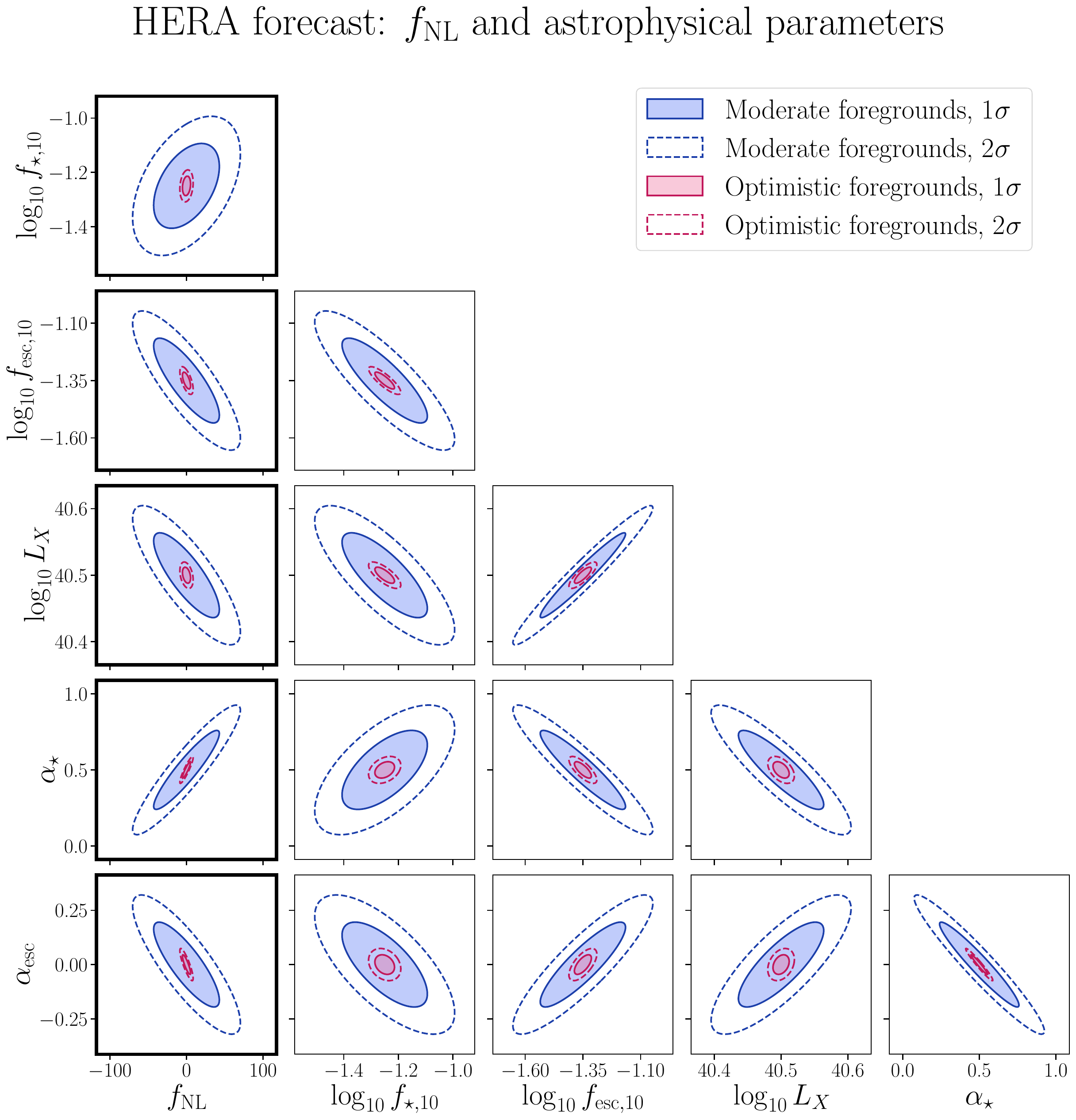}
    \caption{21-cm-only Fisher forecast for $f_{\rm NL}$ and the astrophysical parameters for HERA: $1\sigma$ (solid) and $2\sigma$ (dashed) confidence ellipses under moderate (blue) and optimistic (pink) foregrounds, around the fiducial model of Sec.~\ref{sec:fiducial}, with uninformative priors and marginalized over all other parameters, including the cosmological ones. The first column (thick frames) shows the degeneracies of $f_{\rm NL}$ with the astrophysical parameters; the strongest is with $\alpha_*$. \vspace{-.3cm}}
    \label{fig:corner_astro}
\end{figure}

Figure~\ref{fig:corner_astro} shows the degeneracies between $f_{\rm NL}$ and the astrophysical parameters in the 21-cm-only forecast. The strongest is with the mass dependence of the star-formation efficiency, $\alpha_*$: the signal is sourced mainly by halos below the pivot mass $10^{10}\,M_\odot$, so a steeper $\alpha_*$ suppresses their star formation and delays the signal, compensating the advance produced by positive $f_{\rm NL}$. Similarly, a larger $L_X/{\rm SFR}$ or $f_{{\rm esc},10}$ advances heating or reionization and can offset a negative $f_{\rm NL}$, producing the observed anticorrelations.

Our conclusions are different from the ones in  Ref.~\cite{2013PhRvD..88b3534L}. In that study, the astrophysics of reionization is condensed into a single ionizing efficiency $\zeta$, defined through $M_{\rm ion}=\zeta M_{\rm gal}$, which absorbs the star-formation efficiency, the ionizing-photon yield per baryon, the escape fraction and the mean recombination rate, with the minimum host halo mass fixed at the atomic-cooling threshold. In their model, the imprint of $f_{\rm NL}$ on the reionization history is almost entirely reabsorbed by $\zeta$: raising it from $12$ to $14.3$ reproduces the ionization fraction of an $f_{\rm NL}=300$ model at $z=9$, and the ionized fraction at the midpoint of reionization shifts by $\lesssim10\%$ for $f_{\rm NL}=100$. They concluded that constraints competitive with the CMB would require a futuristic, cosmic-variance-limited survey.
Our forecast marginalizes instead over five astrophysical parameters, so the degeneracy directions are resolved rather than compressed into a single amplitude, and the residual degeneracies described above are those of a realistic source model. Despite this much larger parameter space, we forecast $\sigma(f_{\rm NL})=10.2$ ($2.2$) for HERA under moderate (optimistic) foregrounds, since our forecast draws most of its constraining power from cosmic dawn, where $f_{\rm NL}$ affects the timing of Lyman-$\alpha$ coupling and X-ray heating.

\vspace{-.4cm}
\subsection{Scale-dependent non-Gaussianity}
\label{subsec:results_scale_dependent}
\vspace{-.2cm}

\begin{figure}[t]
    \centering
    \includegraphics[width=\columnwidth]{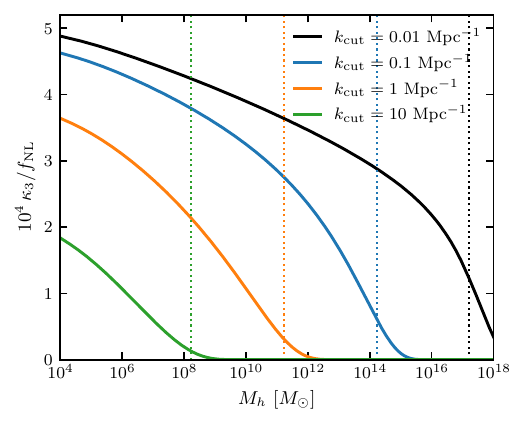}
   \vspace{-.7cm}\caption{Reduced skewness $\kappa_3=\langle\delta_M^3\rangle/\sigma_M^3$ of the linear density field smoothed on mass scale $M$, in units of $f_{\rm NL}$, for four values of the bispectrum cut-off $k_{\rm cut}$. Raising $k_{\rm cut}$ removes large-scale modes from the bispectrum and suppresses $\kappa_3$ at all masses, but its sharpest effect is the vanishing of the skewness for halos much heavier than $M_{\rm cut}=4\pi\bar\rho_m/3k_{\rm cut}^3$, marked by the dotted vertical lines. The case $k_{\rm cut}=0.01\,{\rm Mpc}^{-1}$ is effectively the scale-independent limit assumed in Sec.~\ref{subsec:results_constraints}, as the turnover then lies well above any halo mass realized in the Universe. For $k_{\rm cut}\gtrsim1\,{\rm Mpc}^{-1}$ the skewness is unaffected only for halos below $\sim10^{11}M_\odot$, which leaves no imprint on cluster abundances or the CMB but does alter the abundance of the halos that source the 21-cm signal at cosmic dawn.\vspace{-.2cm}}
    \label{fig:kcut}
\end{figure}

We now restrict the primordial bispectrum to modes above the cut-off scale 
$k_{\rm cut}$ introduced in Sec.~\ref{sec:method}, a scenario essentially
unconstrained by CMB and galaxy surveys. We follow the phenomenological model used for the UVLF in Ref.~\cite{2021JCAP...01..010S}. In our pipeline, the cut-off enters through the factor $\Theta_{\rm cut}$ in Eq.~\eqref{eq:tpf_integral}, so that the skewness overall decreases and modes with $k<k_{\rm cut}$ contribute no skewness to the collapsed fraction, as shown in Fig.~\ref{fig:kcut}. We nonetheless generate the initial conditions with the full, scale-independent local ansatz, since their contribution to the signal is negligible in any case (Sec.~\ref{subsec:ng_ic}). We use the same fiducial model, HERA noise and Fisher analysis as in Sec.~\ref{sec:forecasts}, so the constraints below can be compared directly with Eq.~\eqref{eq:sigma_fnl} and with the small-scale bounds of Ref.~\cite{2021JCAP...01..010S}.

\begin{figure}[t]
    \centering
    \includegraphics[width=\columnwidth]{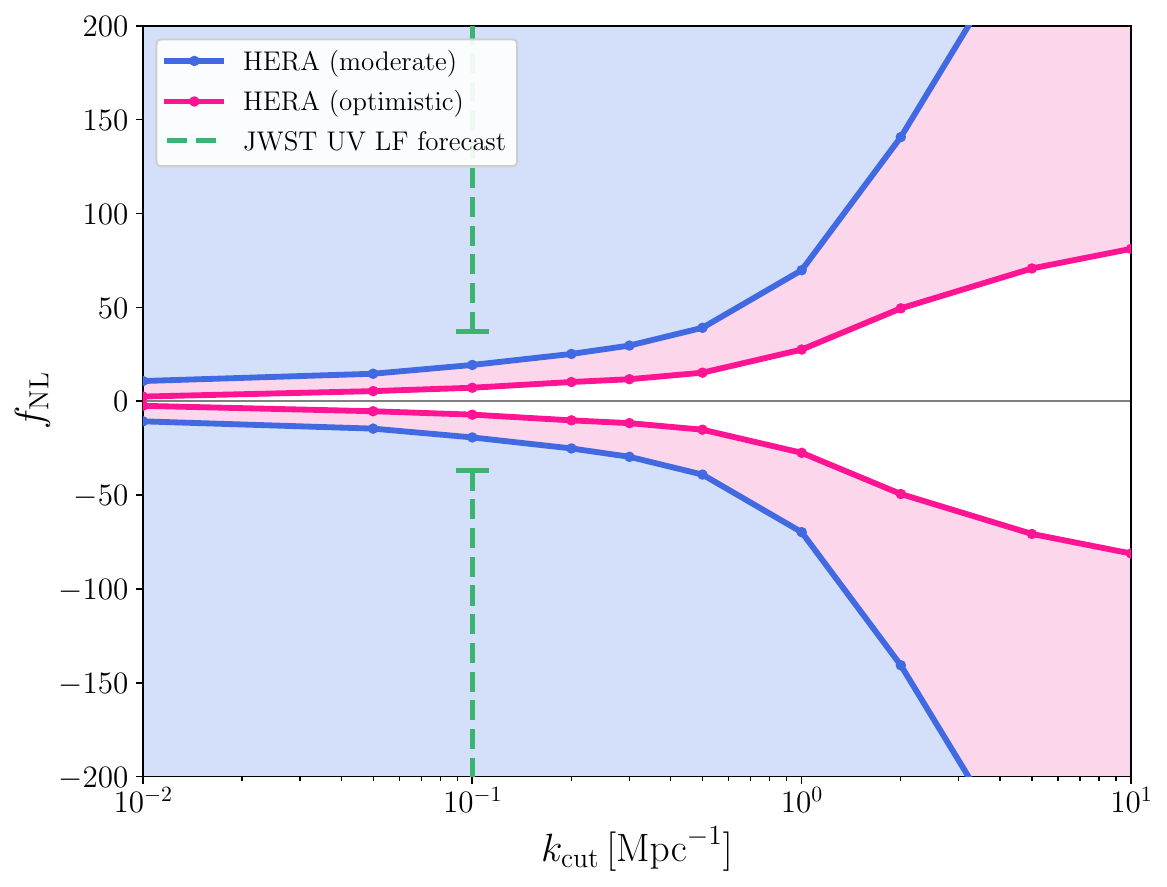}
    \caption{Marginalized $1\sigma$ constraints on $f_{\rm NL}$ as a function of the cut-off scale $k_{\rm cut}$, below which the primordial bispectrum is set to zero, for HERA under moderate (blue) and optimistic (pink) foregrounds, applying the Planck and HERA Phase~I priors of Sec.~\ref{sec:fisher} on all parameters except $f_{\rm NL}$. Shaded regions are excluded at $1\sigma$. The green dashed lines mark the region excluded by the marginalized $1\sigma$ sensitivity of the JWST UVLF at $k_{\rm cut} = 0.1\,{\rm Mpc}^{-1}$~\cite{2021JCAP...01..010S}. Although the constraint degrades steadily with $k_{\rm cut}$, more steeply above $\sim 0.5\,{\rm Mpc}^{-1}$, HERA retains sensitivity beyond the reach of the UVLF.}
    \label{fig:kcut_res}
\end{figure}

In practice, we scan the cut-off between $k_{\rm cut} = 10^{-3}$ and $10\,{\rm Mpc}^{-1}$. For each value, we run a new pair of simulations, sharing the random seed of all other runs, and recompute the symmetric derivative $\partial \Delta^2_{21}/\partial f_{\rm NL}$. Since the fiducial model is Gaussian, the cut-off is inoperative at $f_{\rm NL} = 0$: the fiducial power spectrum, the noise, and the derivatives with respect to the ten astrophysical and cosmological parameters are unchanged, and only the $f_{\rm NL}$ row and column of the Fisher matrix are replaced at each $k_{\rm cut}$. The resulting $1\sigma$ uncertainties are shown in Fig.~\ref{fig:kcut_res}, and Table~\ref{tab:kcut_constraints} lists them at representative values of $k_{\rm cut}$.

The constraint degrades steadily with $k_{\rm cut}$: under moderate foregrounds and without priors it is nearly unchanged up to $k_{\rm cut} \simeq 0.1\,{\rm Mpc}^{-1}$ and then grows rapidly, from $32.1$ to $172.6$ at $k_{\rm cut} = 1\,{\rm Mpc}^{-1}$, while under optimistic foregrounds it already degrades by a factor of $\sim3$ between $k_{\rm cut}=10^{-3}$ and $0.1\,{\rm Mpc}^{-1}$ (Table~\ref{tab:kcut_constraints}).
 Raising the cut-off, the skewness vanishes entirely for halos heavier than $M_{\rm cut} = 4\pi\bar\rho_m k_{\rm cut}^{-3}/3$~\cite{2021JCAP...01..010S}. As $k_{\rm cut}$ grows, $M_{\rm cut}$ decreases and eventually falls below the masses of the halos that source the signal, so that their $f_{\rm NL}$ response largely disappears.

These results make the 21-cm signal competitive for models affecting small scales. At $k_{\rm cut} = 0.1\,{\rm Mpc}^{-1}$, the HST UVLF bound of Ref.~\cite{2021JCAP...01..010S} is $f_{\rm NL} = 71^{+221}_{-119}$ ($1\sigma$), improving to $\pm 37$ for the forecasted JWST sensitivity. HERA under moderate foregrounds reaches $\sigma(f_{\rm NL}) = 19.3$ with priors ($32.1$ without), and the optimistic scenario reaches $7.2$. The constraining power persists to $k_{\rm cut} = 1\,{\rm Mpc}^{-1}$, where UV luminosity functions quickly lose sensitivity: Ref.~\cite{2021JCAP...01..010S} finds that its bounds come mainly from $0.1$--$1\,{\rm Mpc}^{-1}$, and that at $k_{\rm cut} = 1\,{\rm Mpc}^{-1}$ the Hubble Legacy Fields UVLF data prefer a negative $f_{\rm NL}$ at $\sim1.7\sigma$. They proposed 21-cm observations as an independent test of this anomaly, estimating a sensitivity of $f_{\rm NL}\sim10^2$ at this cut-off. For this cut-off, we forecast \(\sigma(f_{\rm NL})=27.5\) under optimistic foreground assumptions. To our knowledge, our $k_{\rm cut} \geq 2\,{\rm Mpc}^{-1}$ results are the first forecasts of $f_{\rm NL}$ sensitivity at these scales, although with weaker constraints.
Extending the analysis to molecular-cooling halos hosting Population III stars~\cite{2022MNRAS.511.3657M} could extend this reach further, since these halos, with $M\sim10^5$--$10^7\,M_\odot$, retain a non-zero skewness up to $k_{\rm cut}\sim25$--$100\,{\rm Mpc}^{-1}$.

\begin{table}[ht!]
\begin{ruledtabular}
\begin{tabular}{lcccc}
 & \multicolumn{2}{c}{Moderate} & \multicolumn{2}{c}{Optimistic} \\
$k_{\rm cut}\,[{\rm Mpc}^{-1}]$ & no prior & with prior & no prior & with prior \\
\colrule
$0.001$ & $28.3$  & $10.2$  & $3.5$  & $2.2$  \\
$0.01$  & $28.7$  & $10.7$  & $4.2$  & $2.5$  \\
$0.1$   & $32.1$  & $19.3$  & $11.2$ & $7.2$  \\
$1$     & $172.6$ & $69.8$  & $42.3$ & $27.5$ \\
$10$    & $365.2$ & $308.5$ & $97.7$ & $81.2$ \\
\end{tabular}
\end{ruledtabular}
\caption{Marginalized $1\sigma$ forecast uncertainties $\sigma(f_{\rm NL})$ for HERA at representative values of the cut-off scale $k_{\rm cut}$, below which the primordial bispectrum is set to zero, for the moderate and optimistic foreground scenarios of Sec.~\ref{sec:detectors}, with and without external priors on all parameters except $f_{\rm NL}$. The smallest cut-offs, $k_{\rm cut} = 10^{-2}-10^{-3}\,{\rm Mpc}^{-1}$, recover the scale-independent forecast of Sec.~\ref{subsec:results_constraints}. The full set of cut-off values is shown in Fig.~\ref{fig:kcut_res}.}
\label{tab:kcut_constraints}
\end{table}

\section{Conclusions}
\label{sec:conclusions}
\vspace{-.2cm}

The 21-cm signal is sourced by the first and rarest halos, whose abundance depends exponentially on the far tail of the density field. This makes it sensitive to primordial non-Gaussianity.
We have implemented local-type primordial non-Gaussianity self-consistently in the semi-numerical code \texttt{21cmFirstCLASS}, both in the initial conditions, generated through Eq.~\eqref{eq:local_png} in each simulation, and in the halo statistics, namely the unconditional HMF via an Edgeworth correction~\cite{2008JCAP...04..014L, 2021JCAP...01..010S}, and the conditional HMF via the complete path-integral expressions of Ref.~\cite{2013MNRAS.428.2765D}, retained without large-scale-environment approximations. We verified, both analytically and numerically (Figs.~\ref{fig:saddle},~\ref{fig:PNG_21cmFASTv4}), that the initial-condition channel alone leaves the signal unchanged: in an excursion-set code, the effect of $f_{\rm NL}$ must be injected through the collapsed-fraction statistics.

Relative to previous work, our approach differs in three respects. Compared with the reionization-only studies~\cite{2011PhRvL.107m1304J, 2013PhRvD..88b3534L}, we include the cosmic-dawn signal, where the rare first halos respond most strongly to $f_{\rm NL}$, and, because the correction enters the conditional collapsed fraction inside the simulation, the environmental mode coupling responsible for the scale-dependent bias enters the forecast directly rather than through a fitted bias model. Compared with the UVLF bounds of Ref.~\cite{2021JCAP...01..010S}, which probe the $f_{\rm NL}$-induced change of the HMF through galaxies at $z=4$--$8$, the 21-cm signal is sourced by far smaller halos at higher redshift, and therefore probes the primordial bispectrum on smaller scales and in a rarer regime of the density field. Finally, by treating the astrophysics of star formation and reionization as free parameters in the forecast, we assess the robustness of the $f_{\rm NL}$ signature against the degeneracies that limit analyses based on the global reionization history alone.

Physically, $f_{\rm NL}$ acts on the 21-cm signal chiefly as a timing shift of cosmic dawn: positive $f_{\rm NL}$ advances Lyman-$\alpha$ coupling and X-ray heating, moving and deepening the absorption minimum and displacing the power-spectrum peaks, with a scale-dependent and sign-asymmetric amplitude response. During reionization, the 21-cm power spectrum is mostly affected by the shift in the bubble mass function and the corresponding impact in the power spectrum, with larger and more connected bubbles preferred when $f_{\rm NL}$ is positive, and vice versa. 

Forecasting for HERA at design sensitivity, with priors from Planck 2018 and HERA Phase~I on the astrophysical and cosmological nuisance parameters, we find
\begin{equation}
    \sigma(f_{\rm NL}) = 10.2 \;\;\text{(moderate)}, \quad
    2.2 \;\;\text{(optimistic)},
\end{equation}
degrading to $28.3$ and $3.5$ when the nuisance parameters are instead marginalized without external priors. The constraining power resides in the large-scale, high-redshift modes of cosmic dawn. Its realization therefore depends less on instrumental sensitivity than on foreground mitigation: a forecast for SKA-Low with the same pipeline yields no improvement over HERA despite the larger collecting area, since the relevant scales are set by the density of short baselines, while the size of the foreground wedge accounts for the factor $\sim 5$ (with priors) between our two scenarios.

Restricting the primordial bispectrum to modes above a cut-off $k_{\rm cut}$, the constraint degrades steadily with $k_{\rm cut}$ but remains informative beyond $k_{\rm cut} \sim 1\,{\rm Mpc}^{-1}$, so the 21-cm signal retains constraining power on scales where the CMB and galaxy surveys lose sensitivity, complementing and extending the UVLF bound of Ref.~\cite{2021JCAP...01..010S}.

Several directions could extend this work. The non-Gaussian corrections to the halo statistics are truncated at the third cumulant, and including higher orders would extend the validity of the forecast to larger $|f_{\rm NL}|$. Adding star formation in molecular-cooling minihalos, whose abundance sits even deeper in the tail of the density distribution, would plausibly increase the sensitivity to $f_{\rm NL}$ at the price of additional astrophysical freedom. Furthermore, our analysis considers only the power spectrum, whereas higher-order statistics can provide complementary information on the non-Gaussianity of the 21-cm signal. In particular, the 21-cm bispectrum has been shown to be a powerful probe of non-Gaussianities of astrophysical origin~\cite{Shimabukuro:2015iqa,Watkinson:2018efd} and the topology of reionization~\cite{Hutter:2019yta}, with forecasts suggesting that its detection may be feasible with LOFAR and HERA on sufficiently large scales~\cite{Yoshiura:2014ria}. A comprehensive analysis of primordial non-Gaussianity constraints incorporating the bispectrum and its covariance with the power spectrum is beyond the scope of this work and is left for the future. 

For scale-independent local PNG, the 21-cm signal will not be the most constraining measurement: the Simons Observatory targets $\sigma(f_{\rm NL}^{\rm local})=1$ through kSZ tomography~\cite{SimonsObservatory:2018koc}, and SPHEREx is designed to reach $\sigma(f_{\rm NL})\sim0.5$ from the clustering of galaxies~\cite{SPHEREx:2014bgr}. The 21-cm signal is, however, subject to different observational systematics. The kSZ constraint requires overlapping galaxy-survey data, and the scale-dependent bias measures the product $f_{\rm NL}b_\phi$ rather than $f_{\rm NL}$ itself, so a detection at the level that would rule out single-field inflation will need confirmation from an independent observable. Moreover, all of these probes constrain the primordial bispectrum only at $k\lesssim0.1\,{\rm Mpc}^{-1}$~\cite{2021JCAP...01..010S}. Measurements during cosmic dawn can test whether fluctuations that are Gaussian on these scales become non-Gaussian on smaller ones.

\begin{acknowledgments}

The code used in this work is publicly available at \url{github.com/slibanore/21cmFirstCLASS_NG}, together with explanatory notebooks. It relies on \texttt{CLASS}~(\url{github.com/lesgourg/class_public}), \texttt{21cmFASTv3}~(\url{github.com/21cmfast/21cmFAST}), \texttt{21cmFirstCLASS}~(\url{github.com/jordanflitter/21cmFirstCLASS}), \texttt{powerbox}~(\url{https://github.com/steven-murray/powerbox}); the implementation of the three point functions is based on analogous functions in \url{github.com/jl-bernal/lim}. For the HERA sensitivity computation we relied on \texttt{21cmSense}~(\url{https://github.com/jpober/21cmSense}). We thank the authors of these codes for making them public and for maintaining and updating them. 

SL is supported by the grant STFC SO Large Project Award (UKRI1164).
SL thanks the Instituto de Física de Cantabria (CSIC-UC) for hospitality during the initial stages of this work. The visit was funded by the project UC-LIME (PID2022-140670NA-I00), financed by MCIN/AEI/10.13039/501100011033/FEDER, UE. 
JLB acknowledges funding from the project UC-LIME (PID2022-140670NA-I00), financed by MCIN/AEI/10.13039/501100011033/FEDER, UE, and from the project DiffWeb (PID2025-173927NB-I00), financed by MICIU/AEI/10.13039/501100011033. The Instituto de Física de Cantabria (IFCA) has been accredited as Unidad de Excelencia María de Maeztu, a distinction awarded by the Spanish State Research Agency for the period 01/06/2026 - 31/05/2030.
XC is supported by the NSFC International (Regional) Cooperation and Exchange Project No. 12361141814, the NSFC grant No.12421003, and by the Specialized Research Fund of State Key Laboratory of Radio Astronomy and Technology.
EDK acknowledges support from the U.S.--Israel
Binational Science Foundation (NSF-BSF grant 2022743 and BSF grant
2024193) and the Israel National Science Foundation (ISF grant 3135/25),
as well as from the joint Israel--China program (ISF--NSFC grant
3156/23).

\end{acknowledgments}

\appendix
\section{Non-Gaussian halo statistics}
\label{app:cond_derivation}
\vspace*{-.2cm}

In this appendix we expand the treatment of Sec.~\ref{sec:method} to explain how $f_{\rm NL}$ enters the halo statistics, by modifying the three-point moments of the smoothed density field (App.~\ref{app:moments}), the unconditional (App.~\ref{app:uncond}) and  conditional (App.~\ref{app:cond}) HMFs. We also  compare the conditional result from Ref.~\cite{2013MNRAS.428.2765D}, which we rely on in our work, with the large-barrier limit adopted in Ref.~\cite{2013PhRvD..88b3534L} (App.~\ref{app:large_barrier}). 

\vspace{-.4cm}
\subsection{Three-point moments of the smoothed density}
\label{app:moments}
\vspace{-.2cm}

The non-Gaussian corrections to the HMF are sourced by the connected three-point moments of the density field smoothed on the halo ($s$) and environment ($l$) scales. At linear order in $f_{\rm NL}$,
\begin{equation}
\mu_{iij}\equiv\big\langle\delta_i\delta_i\delta_j\big\rangle_c,\qquad i,j\in\{s,l\},
\end{equation}
which gives the four independent combinations $\mu_{sss}$, $\mu_{ssl}$, $\mu_{sll}$ and $\mu_{lll}$. Substituting the local bispectrum of Eq.~\eqref{eq:bispectrum} into Eq.~\eqref{eq:tpf_integral},
\begin{equation}
\begin{split}
\mu_{iij} =&\frac{f_{\rm NL}}{4\pi^4}\int dk\,k^2\int dk_1\,k_1^2\int_{-1}^{1} d\mu\,\Theta_{\rm cut}\\
&\times\mathcal M_j(k)\,\mathcal M_i(k_1)\,\mathcal M_i(q)\\
&\times\big[2P_\Phi(k)P_\Phi(k_1)+P_\Phi(k_1)P_\Phi(q)\big],
\end{split}
\label{eq:app_moment3d}
\end{equation}
where $\mathcal M_i(k)$ is the kernel of Eq.~\eqref{eq:kernel}, smoothed on the Lagrangian radius $R_i$ corresponding to $M_i$, $q=\big(k^2+k_1^2+2kk_1\mu\big)^{1/2}$ with $\mu$ the cosine of the angle between $\mathbf{k}$ and $\mathbf{k}_1$, and $\Theta_{\rm cut}$ is defined in Eq.~\eqref{eq:theta_cut}. The asymmetry of the bracket in Eq.~\eqref{eq:app_moment3d} is only apparent: the local bispectrum evaluated on the legs $(k,k_1,q)$ contains the three permutations $P_\Phi(k)P_\Phi(k_1)+P_\Phi(k_1)P_\Phi(q)+P_\Phi(q)P_\Phi(k)$, and since $\mathcal M_i$ appears on both $k_1$ and $q$ the integrand is symmetric under their exchange, so the first and third terms combine. The cut-off $\Theta_{\rm cut}$ removes modes with $k<k_{\rm cut}$ from every leg, which for $k_{\rm cut}>0$ suppresses the moments for masses above $M_{\rm cut}=4\pi\bar\rho_m/3k_{\rm cut}^3$; in the scale-independent case $\Theta_{\rm cut}\to1$.

The moments, like the variance $S(M)=\sigma^2(M)$, are evaluated at $z=0$, so the reduced skewness
\begin{equation}
\kappa_3(M)=\frac{\mu_{sss}(M)}{S^{3/2}(M)}
\label{eq:app_kappa3}
\end{equation}
carries no redshift dependence as well. Thus, in the excursion-set formalism the redshift enters only through the barrier, $\delta_c(z)=\delta_c/D(z)$, where $D(z)$ is the linear growth factor and $\delta_c\simeq1.686$ the critical linear overdensity for spherical collapse.

As detailed in Ref.~\cite{2013MNRAS.428.2765D}, the path-integral solution of Sec.~\ref{subsec:ng_fcoll} involves, besides the moments themselves, their derivatives with respect to the halo mass at fixed environment, $\partial/\partial M_s$, which encode the non-Markovian character of the random walk when the increments are correlated at the three-point level due to non Gaussianities. We evaluate these by differentiating Eq.~\eqref{eq:app_moment3d}, so that each kernel carrying the halo scale contributes
\begin{equation}
    \frac{\partial \mathcal{M}_s(k)}{\partial M_s}
    = \frac{5}{3}\, T(k)\, \frac{\partial W(kR_s)}{\partial R_s}\, \frac{R_s}{3M_s}.
\label{eq:app_dM}
\end{equation}
Each of $\mu_{sss}$, $\mu_{ssl}$ and $\mu_{sll}$ therefore receives one such term per factor of $\mathcal M_s$, while $\partial\mu_{lll}/\partial M_s=0$.

\vspace*{-.4cm}

\subsection{Unconditional halo mass function}
\label{app:uncond}
\vspace*{-.2cm}

As described by Eq.~\eqref{eq:edgeworth}, for weak non-Gaussianity the PDF of $\delta_{M_h}$ can be expanded about a Gaussian through an Edgeworth series $p(\nu)$, where $\nu=\delta_{M_h}/\sigma(M_h)$ is the smoothed density in units of its root mean square. 
The expansion requires the Hermite polynomials $H_n$, defined through the derivatives of the Gaussian $\phi(\nu)=e^{-\nu^2/2}/\sqrt{2\pi}$ as
\begin{equation}
\phi(\nu)H_n(\nu)=(-1)^n\frac{d^n\phi}{d\nu^n},
\label{eq:app_hermite_def}
\end{equation}
so that $H_2=\nu^2-1$, $H_3=\nu^3-3\nu$, etc. This also implies
\begin{equation}
\frac{d(\phi H_m)}{d\nu}=-\phi H_{m+1} \Rightarrow
\int_{\nu}^{\infty}\phi H_n\,d\nu'=\phi(\nu)H_{n-1}(\nu),
\label{eq:app_hermite}
\end{equation}
since $\phi H_m\to0$ as $\nu\to\infty$. 

The unconditional collapsed fraction is the probability that the smoothed density exceeds the barrier $\nu_c$,
\begin{equation}
F(M)=\int_{\nu_c}^{\infty}p(\nu)d\nu.
\label{eq:app_Fdef}
\end{equation}
Applying Eq.~\eqref{eq:app_hermite} term by term to Eq.~\eqref{eq:app_Fdef} gives
\begin{equation}
F(M)=\frac12{\rm erfc}\left(\frac{\nu_c}{\sqrt2}\right)
+\phi(\nu_c)\sum_{n=1}^{3}c_n\kappa_3^nH_{3n-1}(\nu_c),
\label{eq:app_F}
\end{equation}
and differentiating with respect to mass (we indicate the derivative by $'$ for brevity), we obtain 
\begin{equation}
\begin{split}
\frac{dF}{dM}=&-\phi(\nu_c)\nu_c'
\Big[1+\sum_{n=1}^{3}c_n\kappa_3^nH_{3n}(\nu_c)\Big]\\
&+\phi(\nu_c)\sum_{n=1}^{3}n c_n\kappa_3^{n-1}\kappa_3'H_{3n-1}(\nu_c).
\end{split}
\label{eq:app_dFdM}
\end{equation}
Finally, dividing by $-\phi(\nu_c)\nu_c'$, which is Eq.~\eqref{eq:app_dFdM} evaluated in the Gaussian case $\kappa_3=0$, yields $R_{\rm EW}$ of Eq.~\eqref{eq:R_EW}. Since $dn/dM=-(\bar\rho_m/M)\,dF/dM$ and the prefactor carries no dependence on $f_{\rm NL}$, the same factor corrects collapsed fraction and HMF alike. 

At first order in $f_{\rm NL}$, the correction factor reduces to
\begin{equation}
R_{\rm EW}\simeq1+\frac{\kappa_3}{6}H_3(\nu_c)-\frac{\kappa_3'}{6\nu_c'}H_2(\nu_c),
\label{eq:app_REW1}
\end{equation}
which is Eq.~(26)--(27) of Ref.~\cite{2021JCAP...01..010S} and, for a Press–Schechter barrier rather than the Sheth–Tormen one adopted here, the HMF of Ref.~\cite{2008JCAP...04..014L}.

\vspace*{-.4cm}

\subsection{Conditional halo mass function}
\label{app:cond}
\vspace*{-.2cm}

Following Ref.~\cite{2013MNRAS.428.2765D}, the triple sum in Eq.~\eqref{eq:W_correction} is split according to whether each step lies above or below the environmental scale, and at leading order each correlator is replaced by its value at the endpoint scales:
\begin{align}
  \sum_{i,j,k=1}^{s}\langle\delta_i\delta_j\delta_k\rangle_c\,
  \partial_i\partial_j\partial_k
  \simeq
  &\mu_{lll}\!\sum_{i,j,k=1}^{l}\!\partial_i\partial_j\partial_k
  \\
  &+\mu_{sss}\!\!\sum_{i,j,k=l+1}^{s}\!\!\partial_i\partial_j\partial_k
  \nonumber\\
  &+3\mu_{sll}\sum_{i,j=1}^{l}\sum_{k=l+1}^{s}\partial_i\partial_j\partial_k
  \nonumber\\
  &+3\mu_{ssl}\sum_{i=1}^{l}\sum_{j,k=l+1}^{s}\partial_i\partial_j\partial_k .\nonumber
  \label{eq:app_split}
\end{align}
Evaluating the sums in the continuum limit gives Eq.~\eqref{eq:fcoll_correction}, which we write as
\begin{equation}
  f^{(1)}_{\rm coll}=\big[\mathcal A\chi+\mathcal B\psi+\mathcal C\omega\big]
  \frac{\partial f^{\rm gm}_{\rm coll}}{\partial S_s},
  \label{eq:app_f1}
\end{equation}
with $\psi$ and $\omega$ from Eq.~\eqref{eq:psi_omega} and, writing $\Delta \equiv \delta_c - \delta_l$ and $\Delta S\equiv S_s-S_l$,
\begin{equation}
  \chi\equiv\frac{1}{3}\Big(\frac{\Delta}{\Delta S}-\frac{1}{\Delta}\Big),
  \qquad
  \frac{\partial f^{\rm gm}_{\rm coll}}{\partial S_s}
  =\frac{\Delta\,e^{-\Delta^2/2\Delta S}}{\sqrt{2\pi}\,\Delta S^{3/2}}
  \label{eq:app_chi}
\end{equation}
The result assumes $\delta_l<\delta_c$ and a sharp-$k$ filter. 

The collapsed fraction feeds the radiation fields of Sec.~\ref{sec:21cm}. Because these depend on star-formation and escape efficiencies, which are mass dependent, what enters there is not $f_{\rm coll}$ itself but the conditional HMF, obtained by differentiating it with respect to $M_s$ at fixed $(S_l,\delta_l)$. Applying this to Eq.~\eqref{eq:app_f1} gives
\begin{equation}
  \frac{dn}{dM_s}\bigg|_{\rm NG}
  =\frac{dn}{dM_s}\bigg|_{\rm gm}\,R_{\rm cond}(M_s,z\,|\,\delta_l,M_l),
  \label{eq:app_cmf}
\end{equation}
with
\begin{equation}
\begin{split}
  R_{\rm cond}\equiv 1&+\big(\partial_{S_s}\mathcal A+\alpha \mathcal A\big)\chi
  +\big(\partial_{S_s}\mathcal B+\beta \mathcal B\big)\psi\\
  &+\big(\partial_{S_s}\mathcal C+\gamma \mathcal C\big)\omega,
\end{split}
  \label{eq:app_Rcond}
\end{equation}
where $dn/dM_s|_{\rm gm}$ is the Gaussian-Markovian conditional mass function, Eq.~\eqref{eq:hmf} with $f_{\rm coll}\to f^{\rm gm}_{\rm coll}$. With $'$ denoting $d/dM_s$, the derivatives of the moment combinations are
\begin{align}
  \partial_{S_s}\mathcal A&=\big(\mu_{sss}'-3\mu_{ssl}'+3\mu_{sll}'\big)\big/S_s',
  \nonumber\\
  \partial_{S_s}\mathcal B&=\big(\mu_{ssl}'-2\mu_{sll}'\big)\big/S_s',
  \label{eq:app_dABC}\\
  \partial_{S_s}\mathcal C&=\mu_{sll}'\big/S_s'.
  \nonumber
\end{align}
The coefficients $\alpha$, $\beta$ and $\gamma$ are logarithmic derivatives,
\begin{equation}
  \alpha=\frac{\partial\ln(\chi\,f')}{\partial S_s},\qquad
  \beta=\frac{\partial\ln(\psi\,f')}{\partial S_s},\qquad
  \gamma=\frac{\partial\ln(\omega\,f')}{\partial S_s},
  \label{eq:app_abg_def}
\end{equation}
with $f'\equiv\partial f^{\rm gm}_{\rm coll}/\partial S_s$. Writing $x\equiv\Delta S/\Delta^2$, they read
\begin{align}
  \alpha&=\frac{1}{\Delta^2}\Big[\frac{1}{2x^2}-\frac{5}{2x}-\frac{1}{1-x}\Big],
  \nonumber\\
  \beta&=\frac{1}{2\Delta^2}\Big[\frac{1}{x^2}-\frac{3}{x}\Big],
  \label{eq:app_abg}\\
  \gamma&=\frac{1}{2\Delta^2}\Big[\frac{1}{x^2}-\frac{1}{x}\Big].
  \nonumber
\end{align}
The pole of $\alpha$ at $x=1$ is cancelled by the zero of $\chi$, and the product is finite,
\begin{equation}
  \alpha\chi=\frac{1-6x+3x^2}{6\,\Delta^3x^3}.
  \label{eq:app_alphachi}
\end{equation}
In the limit $\delta_l\to0$, $S_l\to0$, one finds $\mathcal B,\mathcal C\to0$, $\Delta\to\delta_c$ and $x\to\nu_c^{-2}$, and Eq.~\eqref{eq:app_cmf} reduces to Eq.~\eqref{eq:app_REW1}. The conditional and unconditional corrections therefore agree term by term at first order in $f_{\rm NL}$.

\vspace*{-.4cm}

\subsubsection{Comparison with the large-barrier limit}
\label{app:large_barrier}
\vspace*{-.2cm}

Our treatment of the EoR follows Ref.~\cite{2013PhRvD..88b3534L} closely, with one difference: we evaluate the conditional collapsed fraction of Eq.~\eqref{eq:app_f1} as derived in Ref.~\cite{2013MNRAS.428.2765D}, whereas Ref.~\cite{2013PhRvD..88b3534L} works in a large-barrier limit. This appendix identifies what that limit discards and quantifies its impact.

Reference~\cite{2013PhRvD..88b3534L} builds on the work of Ref.~\cite{Adshead:2012hs}, and computes the non-Gaussian corrections to the collapsed fraction
under two conditions, \[\delta_c^2(z)\gg S_l, \quad \delta_c(z)\gg|\delta_l|,\] 
which enter our collapsed fraction, Eq.~\eqref{eq:fcoll_correction}, through
\begin{equation}
y\equiv\frac{\delta_c\Delta}{S_l},
\qquad
\mathcal K=\coth y=1+2e^{-2y}+\mathcal O(e^{-4y}).
\label{eq:app_y}
\end{equation}
Assuming $\delta_c\gg|\delta_l|$ implies $\Delta\simeq\delta_c$ and hence $y\simeq\delta_c^2/S_l$. Under the first condition, $y\gg1$ and the hyperbolic factors saturate, reducing the geometric weights to
\begin{equation}
\psi\to\frac{\delta_l}{S_l},
\qquad
\omega\to\frac{\Delta S\,(\delta_l^2-S_l)}{S_l^2\,\Delta}.
\label{eq:app_LB}
\end{equation}
With this form of $\psi$ and setting $\mathcal C=0$, Eq.~\eqref{eq:app_f1} becomes
\begin{equation}
f^{(1)}_{\rm coll,LB}=\Big[\mathcal A\chi+\mathcal B\frac{\delta_l}{S_l}\Big]
\frac{\partial f^{\rm gm}_{\rm coll}}{\partial S_s},
\label{eq:app_fLB}
\end{equation}
which reproduces Eq.~(5) of Ref.~\cite{2013PhRvD..88b3534L} term by term.

\begin{figure}[t]
    \centering
    \includegraphics[width=\linewidth]{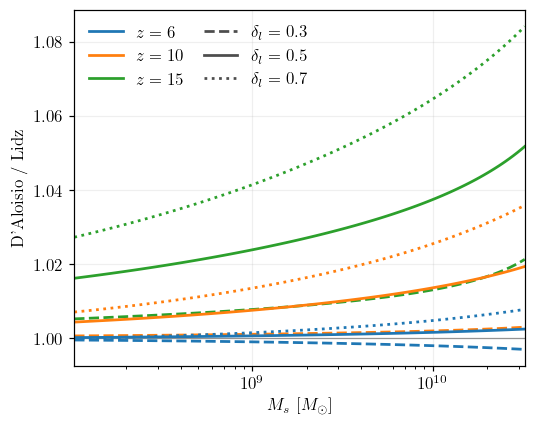}
    \caption{Ratio of the conditional collapsed-fraction correction computed with the full expression of Ref.~\cite{2013MNRAS.428.2765D} to the large-barrier form adopted in Ref.~\cite{2013PhRvD..88b3534L}, as a function of halo mass, for three redshifts (colours) and three environment overdensities (line styles), at fixed region mass $M_l=10^{12}M_\odot$. As described in the text, the departure from unity measures the contribution of the $\mathcal{C}\omega$ term, which Ref.~\cite{2013PhRvD..88b3534L} drops. }
    \label{fig:Lidz}
\end{figure}
We assess the large-barrier approximation near the ionization threshold. In the algorithm of Ref.~\cite{2013PhRvD..88b3534L}, a region is ionized once $\zeta f_{\rm coll}\geq1$, so the regions that matter lie close to the threshold $f^{\rm gm}_{\rm coll}\approx1/\zeta$, i.e.\ at
\begin{equation}
\Delta\approx\sqrt{2\Delta S}\,{\rm erfc}^{-1}(1/\zeta).
\label{eq:app_threshold}
\end{equation}
For their fiducial $\zeta=12$ at $z=9$, with $S_l\approx3$ at the peak of the bubble size distribution, this gives $y\approx40$, so the exponential correction in Eq.~\eqref{eq:app_y} is negligible. Our situation differs in that the efficiencies are mass dependent and Eq.~\eqref{eq:app_threshold} cannot be inverted for a single barrier; nevertheless, evaluating $y$ directly over the halo masses, region sizes and redshifts relevant to our simulations gives $y\gtrsim10$ throughout. The exponential correction to Eq.~\eqref{eq:app_LB} is therefore irrelevant here as well, despite $\delta_l$ not being small compared with $\delta_c$.

In practice, then, the full and large-barrier expressions differ only through the $\mathcal C\omega$ term, which Ref.~\cite{2013PhRvD..88b3534L} discards. Figure~\ref{fig:Lidz} shows the resulting difference at the level of the collapsed fraction. At $z=6$ the two agree to better than $0.5\%$, but the discrepancy grows with redshift, reaching a few per cent at $z=10$ and up to $8\%$ at $z=15$, and increases with the environment overdensity and with halo mass. The trend follows the peak height $\nu\propto\delta_c(z)/\sigma(M)$ that governs every non-Gaussian correction: the $\mathcal C$ term is subdominant where it was originally neglected, during the epoch of reionization, and becomes significant at cosmic dawn, the regime that this work adds. Because the conditional rate is renormalized to the global mean in our implementation, the term redistributes ionizing and heating photons spatially rather than changing their total number. This is relevant for our forecast, because a correction affecting only the photon budget would be reabsorbed into the star-formation and escape efficiencies, as it is in Ref.~\cite{2013PhRvD..88b3534L}, whereas one acting on the spatial distribution at fixed total is not degenerate with them.

\vspace{-.4cm}

\section{Validity of the perturbative corrections}
\label{app:saddlepoint}
\vspace*{-.2cm}

The non-Gaussian corrections we introduced in our implementation are truncated expansions: the unconditional HMF is corrected by a series in the reduced skewness $\kappa_3$, and the conditional HMF is computed at first order in the three-point function. Both can turn negative or diverge at large $|f_{\rm NL}|$, large $M_h$ and high $z$, exactly where the halos are rarest. In this appendix we first introduce a diagnostic $\varepsilon$ to quantify the size of the non-Gaussian correction and the reliability of the perturbative treatment. We then test our implementation against a non-perturbative saddlepoint evaluation of the same rates, built from the same third-order cumulants. Saddlepoint techniques were already applied to the unconditional non-Gaussian HMF, e.g.\ in Ref.~\cite{2000ApJ...541...10M}; we extend them to the conditional case. Because the saddlepoint construction drops the mass-derivative terms retained in Eqs.~\eqref{eq:app_dFdM} and~\eqref{eq:app_cmf}, we use it only as a reference, to check whether the truncated series is breaking down, and not in the analysis of the main text.

\vspace{-.4cm}
\subsection{Validity diagnostic}
\label{app:validity}
\vspace{-.2cm}

We quantify the size of the non-Gaussian correction by the magnitude of the leading Edgeworth term evaluated at the barrier,
\begin{equation}
\varepsilon\equiv\left|\frac{\kappa_3\,H_3(\nu_c)}{6}\right|
\label{eq:epsilon_diag}
\end{equation}
which is linear in $f_{\rm NL}$ and grows as $|\kappa_3|\nu_c^3/6$. The expansion is reliable where $\varepsilon\ll1$, whereas $\varepsilon\gtrsim1$ signals that the first-order correction is as large as the Gaussian rate itself and the series can no longer be truncated there. For this reason, Eq.~\eqref{eq:R_EW} retains terms up to $\mathcal O(\kappa_3^3)$.
The condition $\varepsilon<1$ is necessary but not sufficient. Since it is built from the leading term alone, this diagnostic omits the mass derivative of $\kappa_3$ and the higher-order terms, and does not test sensitivity to the filter. It also vanishes at $\nu_c=\sqrt3$, where $H_3(\sqrt3)=0$ for any $\kappa_3$, producing a spurious band of apparent reliability. We therefore also require that the second- and third-order terms of Eq.~\eqref{eq:R_EW} together contribute less than $10\%$ of the total.

\begin{figure*}[ht!]
    \centering
    \includegraphics[width=\linewidth]{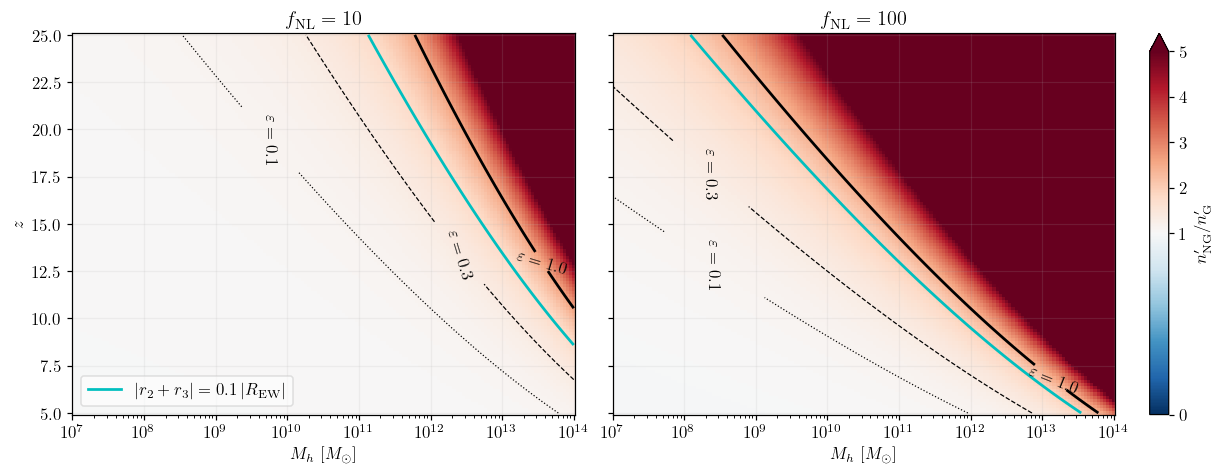}
    \caption{Validity of the Edgeworth expansion for the unconditional HMF correction $n'_{\rm NG}/n'_{\rm G}$, shown across the $(M_h,z)$ plane for $f_{\rm NL}=10$ (left) and $f_{\rm NL}=100$ (right) on a common colour scale. Black contours show the diagnostic $\varepsilon$ of Eq.~\eqref{eq:epsilon_diag} at $0.1$ (dotted), $0.3$ (dashed) and $1$ (solid); since $\varepsilon\propto f_{\rm NL}$, the contours of the two panels map onto one another under a factor of ten. The cyan contour marks where the second- and third-order terms of Eq.~\eqref{eq:R_EW} together change the result by $10\%$. }
    \label{fig:epsilon}
\end{figure*}

Figure~\ref{fig:epsilon} shows the unconditional correction $n'_{\rm NG}/n'_{\rm G}$ across the $(M_h,z)$ plane for $f_{\rm NL}=10$ and $f_{\rm NL}=100$, with contours of $\varepsilon$ overlaid. The correction grows steeply towards high mass and high redshift, tracking the peak height $\nu_c\propto\delta_c(z)/\sigma(M_h)$ that controls $H_3$, and since $\varepsilon\propto f_{\rm NL}$ the contours simply shift by one decade between the two panels. At $f_{\rm NL}=10$ the expansion is controlled over most of the plane, with $\varepsilon$ exceeding unity over $12\%$ of the grid, confined to the rare-halo corner at high $M_h$ and high $z$.  At $f_{\rm NL}=100$, the fraction rises to $44\%$. 
The cyan contour marks where the second- and third-order terms of Eq.~\eqref{eq:R_EW} together change the result by $10\%$. It lies
systematically inside the $\varepsilon=1$ line, since for $\nu_c\gg1$ the Hermite polynomials reduce to $H_{3n}\to\nu_c^{3n}$, so that the $n$-th term of the sum in Eq.~\eqref{eq:R_EW}, $r_n$ reduces to $r_n\to\varepsilon^n/n!$ for $f_{\rm NL}>0$ (with alternating signs for $f_{\rm NL}<0$), and $R_{\rm EW}\to1+\varepsilon+\varepsilon^2/2+\varepsilon^3/6$, the exponential series truncated at third order. Requiring $|r_2+r_3|<0.1\,|R_{\rm EW}|$ then gives $\varepsilon\lesssim0.5$ ($0.4$ for negative $f_{\rm NL}$); the higher-order terms we retain extend the usable range by roughly a factor of two in $f_{\rm NL}$ relative to a first-order treatment, but they do not rescue the regime $\varepsilon\gtrsim1$.
The halo masses and redshifts that source the cosmic-dawn and EoR signals, $M\lesssim10^{11}M_\odot$ at $z\lesssim20$, lie inside the controlled region for the $|f_{\rm NL}|$ values relevant to our forecast, though the margin narrows towards the high-mass, high-redshift corner. The illustrative models of Fig.~\ref{fig:global} and~\ref{fig:ps} use $f_{\rm NL}=100$ to make the effect visible and therefore approach the boundary of validity; they are not used quantitatively. The forecast itself is unaffected: the Fisher matrix is evaluated at the Gaussian fiducial $f_{\rm NL}=0$, where the correction vanishes, with a derivative step $\Delta f_{\rm NL}=10$ that keeps every evaluation well inside the regime $\varepsilon\lesssim0.5$ over the mass and redshift range that carries the signal.

\vspace*{-.4cm}
\subsection{Saddlepoint expansion}
\vspace*{-.4cm}

As a further check on the stability of our results, we have implemented the non-Gaussian corrections through a saddlepoint approximation and compared them with the expansions used in the main text.
The idea is as follows. The PDF of the smoothed density is the inverse Laplace transform of the moment generating function,
\begin{equation}
p(\delta)=\frac{1}{2\pi i}\int {\rm d}\lambda e^{K(\lambda)-\lambda\delta}
\label{eq:app_invlaplace}
\end{equation}
with $K(\lambda)=\ln\langle e^{\lambda\delta}\rangle$ the cumulant generating function. This has a  stationary point in $\lambda_*$, defined by $K'(\lambda_*)=\delta$, which is a saddle of the exponent in the complex plane, whence the name. Differently from the Edgeworth expansion, where one expands the non-Gaussian part of $e^{K}$ and truncates the resulting series, the saddlepoint keeps the cumulants in the exponent and evaluates the integral asymptotically. The former case amounts to perturbing about the Gaussian PDF and degrades in the tail, where successive terms grow as powers of $\nu$, while in the latter the skewness is resummed rather than truncated. The relation between the two is the one already visible in App.~\ref{app:validity}: for $\nu_c\gg1$, the Edgeworth series reduces to $1+\varepsilon+\varepsilon^2/2+\varepsilon^3/6$, the first three terms of the exponential that the saddlepoint construction produces.

\vspace*{-.4cm}
\subsubsection{Unconditional halo mass function}
\label{app:sp_uncond}
\vspace*{-.2cm}

When the density field is smoothed on a single scale we need only the variance $S$ and the third cumulant $\mu\equiv\mu_{sss}$, so that
\begin{equation}
K(\lambda)\simeq\frac{S\lambda^2}{2}+\frac{\mu \lambda^3}{6}.
\label{eq:app_K1}
\end{equation}
Evaluating Eq.~\eqref{eq:app_invlaplace} at the saddle $\lambda_*$ gives 
\begin{equation}
p_{\rm SP}(\delta)=\frac{\exp\big[K(\lambda_*)-\lambda_*\delta\big]}{\sqrt{2\pi K''(\lambda_*)}},
\label{eq:app_pSP}
\end{equation}
which solves to
\begin{equation}
\lambda_*=\frac{2\delta}{S+\sqrt{Q}},
\qquad
K''(\lambda_*)=\sqrt{Q},
\label{eq:app_tstar}
\end{equation}
with $Q(\delta)\equiv S^2+2\mu\delta$. Of the two solutions, we kept the one reducing to the Gaussian saddle $\lambda_*=\delta/S$ as $\mu\to0$.

Three properties make Eq.~\eqref{eq:app_pSP} a useful cross-check. It is exact for a Gaussian field, reducing to $e^{-\delta^2/2S}/\sqrt{2\pi S}$ at $\mu=0$. To first order in $\mu$ it reproduces the leading Edgeworth term, $p_{\rm SP}/p_{\rm G}\simeq1+\kappa_3H_3(\nu)/6$, so it is built from the same information as Eq.~\eqref{eq:edgeworth} and differs only in how the higher orders are organized. Finally, it is positive wherever a real saddle exists, with a relative error that stays bounded in the tail, whereas the truncated Edgeworth series can  become comparable to the PDF itself, or negative.

\begin{figure*}[ht!]
    \centering
    \includegraphics[width=\linewidth]{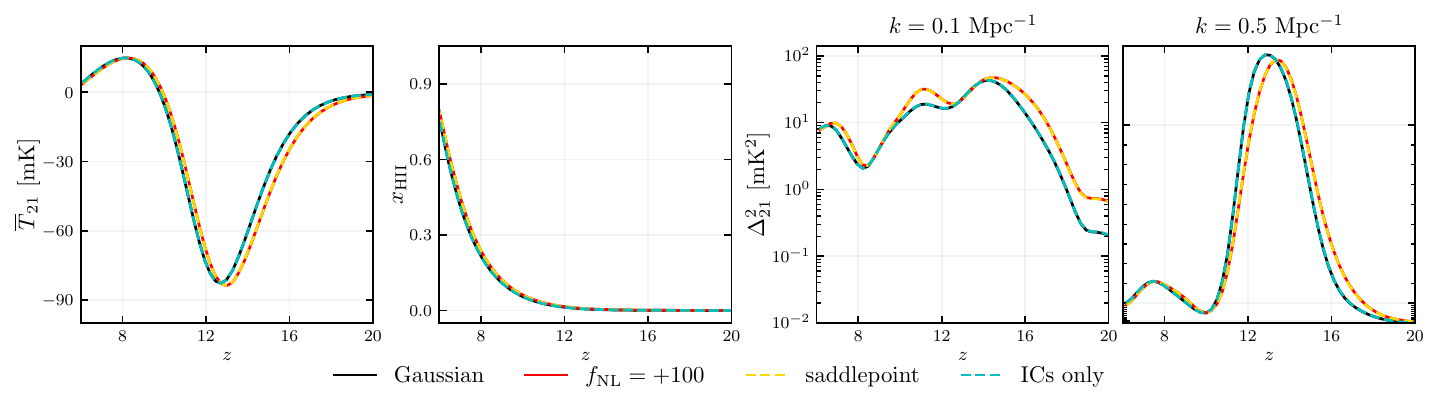}
    \caption{Consistency between the perturbative implementation used in our analysis and the saddlepoint construction of App.~\ref{app:saddlepoint}, for $f_{\rm NL}=100$. From left to right: the global 21-cm signal, the ionized fraction, and the power spectrum at $k=\{0.1,0.5\}\,{\rm Mpc}^{-1}$. The Gaussian run (black) is shown for reference, together with the full non-Gaussian run used in the main text (red). On top of them, we show the result obtained when the collapsed-fraction corrections are replaced by their saddlepoint counterparts (gold dashed); for completeness, we also show the case in which $f_{\rm NL}$ enters only through the initial conditions (IC, cyan dashed). The saddlepoint curves track the main implementation in both sign and amplitude, confirming that the truncation of the series in $\kappa_3$ is not driving the signal. The IC-only run is indistinguishable from the Gaussian case, as discussed in Sec.~\ref{subsec:ng_ic}.}
    \label{fig:saddle}
\end{figure*}

For the unconditional HMF we therefore replace $R_{\rm EW}$ of Eq.~\eqref{eq:R_EW} by the ratio of the saddlepoint and Gaussian PDFs at the Sheth--Tormen barrier $\delta_{\rm ST}\equiv\sqrt{a_{\rm ST}}\,\delta_c$, consistent with the definition of $\nu_c$ in Eq.~\eqref{eq:R_EW},
\begin{equation}
R_{\rm SP}=\frac{p_{\rm SP}(\delta_{\rm ST})}{p_{\rm G}(\delta_{\rm ST})}
=\sqrt{\frac{S}{\sqrt{Q_c}}}
\exp\left[K(\lambda_*)-\lambda_*\delta_{\rm ST}+\frac{\delta_{\rm ST}^2}{2S}\right],
\label{eq:app_RSP}
\end{equation}
with $Q_c\equiv Q(\delta_{\rm ST})$ and $\lambda_*$ evaluated at $\delta=\delta_{\rm ST}$. This is not identical to $R_{\rm EW}$ even at first order: it corrects the PDF at the barrier, whereas $R_{\rm EW}$ corrects the crossing rate, which also involves the mass derivative of the skewness. The comparison therefore tests the truncation of the series in $\kappa_3$, not the treatment of the derivative, and it is shown in Figure~\ref{fig:saddle}.

A real saddle exists only for $Q_c>0$. For $f_{\rm NL}>0$ this is automatic. For $f_{\rm NL}<0$, writing $\mu=\kappa_3S^{3/2}$, the condition becomes $|\kappa_3|\,\nu_c<1/2$, with $\nu_c=\delta_{\rm ST}/\sqrt{S}$. Beyond that point the truncated cubic cumulant generating function describes no probability distribution at all and neither treatment can be trusted; the conservative fallback adopted there is to rely on the Gaussian collapsed fraction, with non-Gaussian correction set to zero.

\vspace*{-.4cm}

\subsubsection{Conditional halo mass function}
\label{app:sp_cond}
\vspace*{-.2cm}

The conditional problem involves the joint distribution of the density on the halo and environment scales, whose cumulant generating function truncated at third order is
\begin{align}
K(\lambda_s,\lambda_l)&=\frac{1}{2}\big(\lambda_s^2S_s+2\lambda_s\lambda_lC_{sl}+\lambda_l^2S_l\big)\\
&+\frac{1}{6}\big(\lambda_s^3\mu_{sss}+3\lambda_s^2\lambda_l\mu_{ssl}+3\lambda_s\lambda_l^2\mu_{sll}+\lambda_l^3\mu_{lll}\big), \nonumber
\label{eq:app_K2}
\end{align}
where $C_{sl}\equiv\langle\delta_s\delta_l\rangle=S_l$ for a sharp-$k$ filter, consistent with the Gaussian--Markovian baseline of Eq.~\eqref{eq:fcoll_cond_gauss}. The joint saddle solves $\partial K/\partial\lambda_s=\delta_c$ and $\partial K/\partial\lambda_l=\delta_l$. At fixed $\lambda_s$ the second equation is quadratic in $\lambda_l$ and is solved analytically in the same form as Eq.~\eqref{eq:app_tstar}; the remaining equation for $\lambda_s$ is solved by damped Newton--Raphson, starting from the Gaussian solution $\lambda_s^{(0)}=\Delta/\Delta S$ and using the exact derivative $\det H/H_{ll}$ along the curve $\lambda_l(\lambda_s)$, where $H$ is the Hessian of $K$,
\begin{equation}
\begin{split}
H_{ss}&=S_s+\lambda_s\mu_{sss}+\lambda_l\mu_{ssl},\\
H_{sl}&=C_{sl}+\lambda_s\mu_{ssl}+\lambda_l\mu_{sll},\\
H_{ll}&=S_l+\lambda_s\mu_{sll}+\lambda_l\mu_{lll}.
\end{split}
\label{eq:app_hessian}
\end{equation}
The conditional density at the barrier is the ratio between the joint saddlepoint density and the marginal saddlepoint density of $\delta_l$ (i.e.,~Eq.~\eqref{eq:app_pSP} with $(S,\mu)\to(S_l,\mu_{lll})$),
\begin{align}
p(\delta_c|\delta_l)&=\frac{p^{\rm SP}_{\rm joint}(\delta_c,\delta_l)}{p^{\rm SP}(\delta_l)},
\\
p^{\rm SP}_{\rm joint}&=\frac{\exp\big[K(\lambda_s,\lambda_l)-\lambda_s\delta_c-\lambda_l\delta_l\big]}{2\pi\sqrt{\det H}}.
\label{eq:app_pcond}
\end{align}
Building the conditional density from two positive saddlepoints, rather than expanding their ratio, keeps it positive wherever both saddles exist. The first-crossing rate is then
\begin{equation}
\frac{\partial f_{\rm coll}}{\partial S_s}\bigg|_{\rm SP}=\frac{\Delta}{\Delta S}p(\delta_c|\delta_l),
\label{eq:app_rateSP}
\end{equation}
which reduces exactly to the Gaussian--Markovian rate of Eq.~\eqref{eq:app_chi} as the third cumulants vanish. Where the iteration fails to converge or no valid saddle exists, the Gaussian rate is used as a conservative fallback.

Equation~\eqref{eq:app_rateSP} captures the coupling between halo and environment through the mixed moments $\mu_{ssl}$ and $\mu_{sll}$, which enter the conditional density, but it converts that density into a crossing rate using the Gaussian-Markovian relation. It therefore omits both the non-Markovian memory terms and the mass derivatives of the moments retained in Eq.~\eqref{eq:app_cmf}, and the two conditional rates are not expected to coincide even at small $f_{\rm NL}$. We use it accordingly: as a check on the sign, the magnitude and the positivity of the conditional correction at large $|f_{\rm NL}|$, rather than as a precision test. Figure~\ref{fig:saddle} shows the comparison.

\section{Local PNG in {\tt 21cmFASTv4}}
\label{app:png_21cmFASTv4}

\begin{figure*}
\begin{center}
\includegraphics[width=\textwidth]{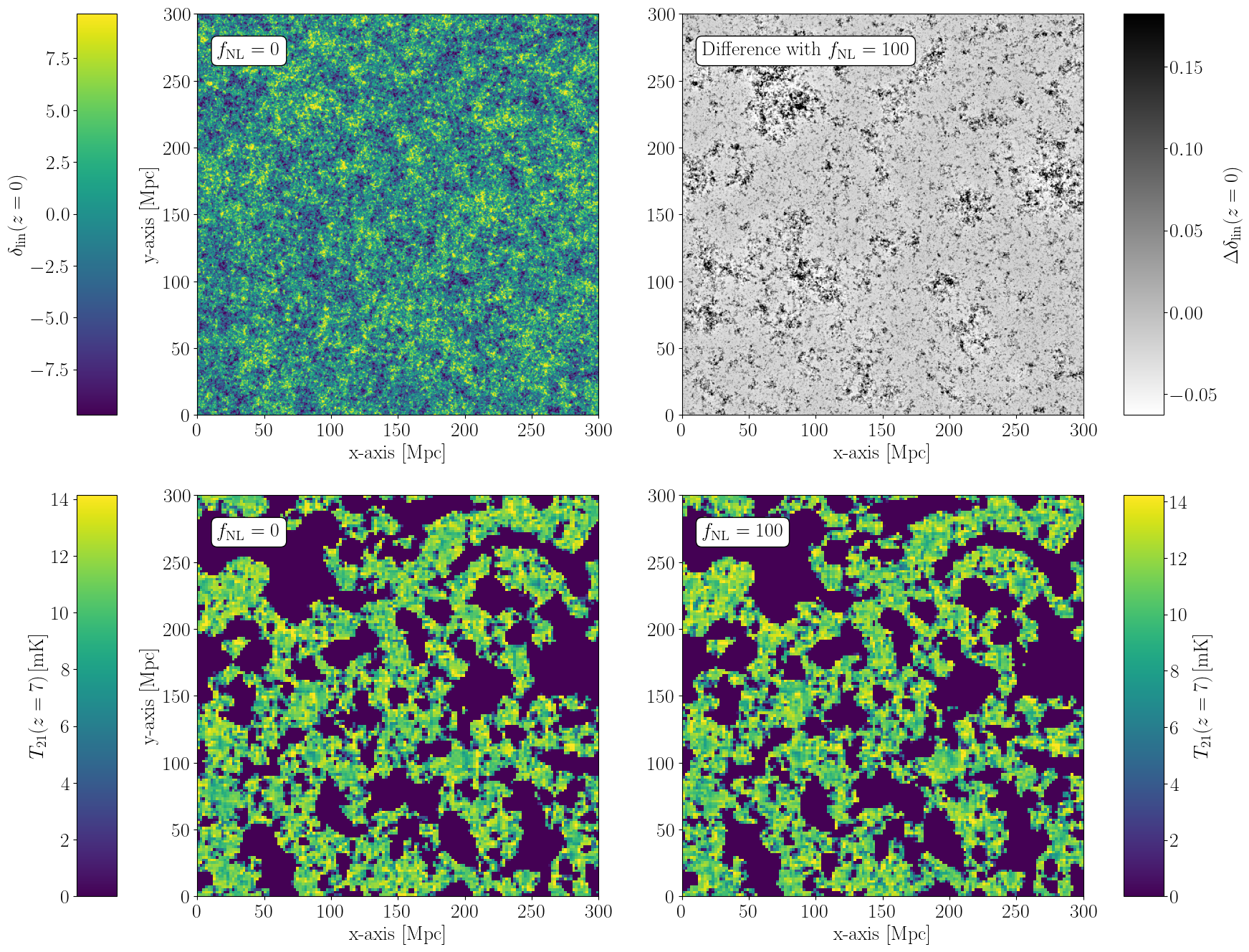}
\caption{The effect of changing \emph{only} the initial conditions with local PNGs on the brightness temperature maps, in a simulation that includes discrete halos ({\tt 21cmFASTv4}~\cite{Davies:2025wsa}). \emph{Upper panels} show the initial conditions for the simulation with and without PNGs of amplitude $f_{\rm NL}=100$, where the right panel shows $\delta_{\rm lin}(f_{\rm NL}=100)-\delta_{\rm lin}(f_{\rm NL}=0)$ for better visualization of the differences. \emph{Bottom panels} show the corresponding brightness temperature at $z=7$. While small differences can be seen, these are of lower order with respect to the differences that modifying the conditional HMF yields.}
\label{fig:PNG_21cmFASTv4}
\end{center}
\end{figure*}

Throughout this work, we have been carrying out our analysis on {\tt 21cmFirstCLASS}~\cite{2024PhRvD.109d3512F, 2024PhRvD.109d3513F, Flitter:2024eay}, which is an extension to {\tt 21cmFASTv3}~\cite{Murray:2020trn, 2022MNRAS.511.3657M}. In this version of {\tt 21cmFAST}, the spatially varying emissivity fields are computed by numerically integrating the conditional HMF over the entire halo mass range. This kind of computation makes an implicit assumption that per-halo astrophysical quantities such as SFR are completely determined by the halo mass. This is an approximation since galaxy formation processes are stochastic in nature, and thus the astrophysical quantities of halos should be drawn from characteristic distributions, rather than being set by deterministic scaling relations~\cite{Nikolic:2024xxo}. This was done in the most recent version of {\tt 21cmFAST}, {\tt 21cmFASTv4}~\cite{Davies:2025wsa}.

More importantly for our analysis, in order to implement stochastic astrophysical scaling relations in {\tt 21cmFASTv4}, the simulation contains discrete halos. These discrete halos are found in the following way. At the lowest redshift of the simulation, large resolved halos above the cell scale are found via the excursion-set formalism, as implemented by the {\tt DEXM} algorithm~\cite{Mesinger:2007pd}, while smaller unresolved halos are found by sampling from the conditional HMF. Given the halo catalog at the lowest redshift of the simulation, halos at higher redshifts are found by sampling the conditional HMF to form consistent merger trees. At all redshifts, while the simulation does not contain discrete halos below a certain mass scale due to memory considerations, these small halos are accounted by performing the deterministic integration over the conditional HMF, similarly as in {\tt 21cmFASTv3}.

In both halo-finding techniques implemented in {\tt 21cmFAST}~v4, the excursion-set finder and the sampling from the conditional HMF, the halo distribution is tied to the underlying matter density field and hence to the initial conditions. If these are modified by local PNG, the halo distribution changes accordingly, which could leave a signature in the brightness-temperature fluctuations. As discussed in Sec.~\ref{subsec:ng_ic}, however, this is not sufficient in general. In a semi-numerical simulation the halos below the grid scale are assigned analytically from a conditional HMF that depends only on the cell overdensity and assumes Gaussian statistics for the unresolved modes, so the corrections of Sec.~\ref{subsec:ng_fcoll} must be added explicitly. By contrast, in an $N$-body simulation the particle spacing is much smaller than the Lagrangian size of any resolved halo, so the density fluctuations that determine its collapse are explicitly present in the initial conditions; their non-Gaussian statistics are carried by the particles and no further modelling is needed.

The initial conditions alone may nevertheless have a larger impact in {\tt 21cmFAST}~v4 than in the grid-based calculation used in this work, since the excursion-set halo finder applies the collapse criterion directly to the realized non-Gaussian field and therefore captures part of the effect for halos above the grid mass.
We have thus modified {\tt 21cmFASTv4} to account for local PNGs in the initial conditions of the simulation. We did not attempt however to modify consistently the HMF or the halo finders in the code, as this is beyond the scope of this work. Figure~\ref{fig:PNG_21cmFASTv4} shows how the output of the {\tt 21cmFASTv4} simulation is affected when only changing the initial conditions with local PNG of amplitude $f_{\rm NL}=100$: the upper row shows that PNG increases the matter density in overdense regions, where the gravitational potential is already strong. The bottom row shows the resulting brightness temperature maps at $z=7$ for the Gaussian and non-Gaussian initial conditions, where we have used the ``latest-discrete" template of {\tt 21cmFASTv4}. While differences between the brightness temperature maps can be observed, as the slightly over-dense regions in the $f_{\rm NL}=100$ case tend to produce larger ionized bubbles, these differences are of lower order, compared to the differences that one obtains when the conditional HMF is properly modified (c.f.~Fig.~\ref{fig:bsd}). This conclusion supports our claim from Sec.~\ref{subsec:ng_ic}.

\bibliographystyle{utcaps}
\bibliography{refs}

\end{document}